\documentclass[10pt,letterpaper,twocolumn]{article}
\usepackage{iftex}
\ifPDFTeX\fi
\ifPDFTeX\usepackage[T1]{fontenc}\usepackage{lmodern}\fi
\usepackage{amsmath,amssymb,graphicx,booktabs,tikz,xcolor}
\usepackage[letterpaper,textwidth=510pt,textheight=666pt,top=54pt,footskip=26pt]{geometry}
\usepackage{caption,xurl}
\definecolor{ink}{HTML}{1E3041}
\definecolor{teal}{HTML}{006C64}
\definecolor{blueink}{HTML}{235E99}
\definecolor{orangeink}{HTML}{B55C10}
\definecolor{redink}{HTML}{AE4337}
\definecolor{vio}{HTML}{67428F}
\definecolor{refblue}{HTML}{193F72}
\usepackage[colorlinks,linkcolor=refblue,citecolor=refblue,urlcolor=refblue]{hyperref}
\hypersetup{pdftitle={When Is a Fixed Measurement Strategy Enough? Direct and Cut Execution for Pauli Groups under a Shared Time Budget},pdfauthor={Markiian Tsymbalista and Ihor Katernyak}}
\makeatletter
\renewcommand\section{\@startsection{section}{1}{\z@}{-13pt plus -2pt minus -2pt}{7pt plus 1pt}{\centering\normalfont\large\scshape}}
\renewcommand\subsection{\@startsection{subsection}{2}{\z@}{-11pt plus -2pt minus -1pt}{5pt plus 1pt}{\normalfont\normalsize\bfseries}}
\renewcommand\paragraph{\@startsection{paragraph}{4}{\z@}{7pt plus 1pt minus 1pt}{-0.6em}{\normalfont\itshape}}
\renewcommand\@seccntformat[1]{\csname the#1\endcsname.\hspace{.55em}}
\makeatother
\newcommand{\maintitle}{When Is a Fixed Measurement Strategy Enough?}
\newcommand{\subtitletext}{Direct and Cut Execution for Pauli Groups under a Shared Time Budget}
\newcommand{\markiianemail}{\href{mailto:markiian.tsymbalista@lnu.edu.ua}{markiian.tsymbalista@lnu.edu.ua}}
\newcommand{\ihoremail}{\href{mailto:ihor.katernyak@lnu.edu.ua}{ihor.katernyak@lnu.edu.ua}}
\newcommand{\authorblock}{%
  \vskip 10pt
  {\large Markiian Tsymbalista\textsuperscript{1*} and Ihor Katernyak\textsuperscript{1}\par}
  \vskip 3pt
  {\small\raisebox{.48ex}{\scriptsize 1}\,Ivan Franko National University of Lviv, Lviv, Ukraine\par}
  \vskip 3pt
  {\footnotesize*\,\textit{Corresponding author}\enspace\markiianemail
  \qquad\textit{Contributing author}\enspace\ihoremail\par}}
\newcommand{\paperheading}{\begin{center}
{\fontsize{18}{21}\selectfont\bfseries \maintitle\par}
\vskip 5pt{\fontsize{13}{16}\selectfont \subtitletext\par}
\authorblock
\end{center}}
\newcommand{\Local}{\mathcal{E}_{\mathrm{intra}}}
\newcommand{\val}[1]{\csname obs#1\endcsname}

\newcommand{\fixbound}{L_{\mathrm{fixed},64}}
\newcommand{\blocktitle}[1]{\paragraph{#1}}
\newcommand{\compactitems}{\setlength{\itemsep}{0pt}\setlength{\parskip}{0pt}\setlength{\parsep}{0pt}\setlength{\topsep}{2pt}}
\newsavebox{\sizebox}
\newcommand{\fit}[1]{\sbox{\sizebox}{#1}\ifdim\wd\sizebox>\linewidth\typeout{FITTING: \the\wd\sizebox\space to \the\linewidth}\resizebox{\linewidth}{!}{\usebox{\sizebox}}\else\usebox{\sizebox}\fi}
\newcommand{\tablein}[1]{\par\smallskip\noindent\makebox[\linewidth]{\fit{#1}}\par\smallskip}
\expandafter\def\csname obsCross\endcsname{0.335}
\expandafter\def\csname obsSource\endcsname{8.46}
\expandafter\def\csname obsFixed\endcsname{4.05}
\expandafter\def\csname obsPrimary\endcsname{9.05}
\expandafter\def\csname obsAlternative\endcsname{15.63}
\expandafter\def\csname obsBroad\endcsname{18.51}
\expandafter\def\csname obsSmall\endcsname{1.00}
\expandafter\def\csname obsPilot\endcsname{3.61}
\expandafter\def\csname obsFirst\endcsname{7.60}
\expandafter\def\csname obsMAEffect\endcsname{0.001759}
\expandafter\def\csname obsMALower\endcsname{0.001423}
\expandafter\def\csname obsMAUpper\endcsname{0.002121}
\expandafter\def\csname obsMAC\endcsname{0.000178}
\expandafter\def\csname obsMACLow\endcsname{-0.000585}
\expandafter\def\csname obsMargin\endcsname{8.27}
\expandafter\def\csname obsTShare\endcsname{45.6}
\expandafter\def\csname obsUniform\endcsname{0.0217866}
\expandafter\def\csname obsCut\endcsname{0.0207846}
\expandafter\def\csname obsDirect\endcsname{0.0220985}
\expandafter\def\csname obsAll\endcsname{0.0199435}
\expandafter\def\csname obsSwitch\endcsname{0.0199435}
\expandafter\def\csname obsOracle\endcsname{0.0217422}
\expandafter\def\csname obsBound\endcsname{0.0217406}
\expandafter\def\csname obsBestTimeMean\endcsname{0.0003949}
\expandafter\def\csname obsBestTimeLo\endcsname{0.0002772}
\expandafter\def\csname obsBestTimeHi\endcsname{0.0005440}
\expandafter\def\csname obsRegretMean\endcsname{0.0000191}
\expandafter\def\csname obsRegretLo\endcsname{0.0000119}
\expandafter\def\csname obsRegretHi\endcsname{0.0000275}
\expandafter\def\csname obsLocalBad\endcsname{148}
\ifXeTeX
\DeclareFontShape{TU}{lmr}{m}{it}{<->"[lmroman10-italic.otf]:mapping=tex-text;"}{}
\fi
\DeclareMathSizes{12}{10.95}{8}{6}

\expandafter\def\csname obsNewRelax\endcsname{7.58}
\expandafter\def\csname obsNewArchive\endcsname{7.61}
\expandafter\def\csname obsNewEllHom\endcsname{0.01948980}
\expandafter\def\csname obsNewArchiveHom\endcsname{0.01949651}
\expandafter\def\csname obsNewMeanCG\endcsname{0.01801250}
\expandafter\def\csname obsNewFreeCG\endcsname{0.01783618}
\expandafter\def\csname obsNewMinCG\endcsname{0.0188959147}
\expandafter\def\csname obsNewMinOther\endcsname{0.0189134949}
\expandafter\def\csname obsNewMargin\endcsname{0.0000175802}
\expandafter\def\csname obsNewClosest\endcsname{117}
\expandafter\def\csname obsNewMany\endcsname{24}
\expandafter\def\csname obsNewWin\endcsname{256}
\expandafter\def\csname obsNewGapSafe\endcsname{0.0000172827}
\expandafter\def\csname obsNewSafePct\endcsname{7.5784}
\expandafter\def\csname obsNewQmid\endcsname{1.8839}
\expandafter\def\csname obsNewQsafe\endcsname{1.7602}
\expandafter\def\csname obsNewNmax\endcsname{1900}
\expandafter\def\csname obsNewTau\endcsname{1.55464}
\expandafter\def\csname obsNewDGarc\endcsname{56}
\expandafter\def\csname obsNewDGfree\endcsname{38}
\expandafter\def\csname obsNewGarc\endcsname{2.36}
\expandafter\def\csname obsNewGfree\endcsname{1.23}
\expandafter\def\csname obsNewUbound\endcsname{0.021011222}
\expandafter\def\csname obsNewLbound\endcsname{0.020738905}
\expandafter\def\csname obsNewUpper\endcsname{0.000272317}
\expandafter\def\csname obsNewUpperPct\endcsname{1.296054}
\expandafter\def\csname obsNewOldCost\endcsname{4.75}
\expandafter\def\csname obsNewOldLoss\endcsname{0.000855}
\expandafter\def\csname obsNewShareDirect\endcsname{99.09}
\expandafter\def\csname obsNewZeroV\endcsname{6960}
\expandafter\def\csname obsNewZeroK\endcsname{49996}
\expandafter\def\csname obsNewRareK\endcsname{4}
\expandafter\def\csname obsNewhitsKA\endcsname{128}
\expandafter\def\csname obsNewmatchKA\endcsname{128}
\expandafter\def\csname obsNewextraKA\endcsname{0.000}
\expandafter\def\csname obsNewhitsMA\endcsname{71}
\expandafter\def\csname obsNewmatchMA\endcsname{71}
\expandafter\def\csname obsNewextraMA\endcsname{1.230}
\expandafter\def\csname obsNewhitsKB\endcsname{3}
\expandafter\def\csname obsNewmatchKB\endcsname{124}
\expandafter\def\csname obsNewextraKB\endcsname{0.020}
\expandafter\def\csname obsNewhitsMB\endcsname{4}
\expandafter\def\csname obsNewmatchMB\endcsname{124}
\expandafter\def\csname obsNewextraMB\endcsname{0.125}
\expandafter\def\csname obsNewMBmix\endcsname{12}
\expandafter\def\csname obsNewMBold\endcsname{5}
\expandafter\def\csname obsNewMBpct\endcsname{3.308}
\begin{document}
\twocolumn[{
\paperheading
\begin{center}\begin{minipage}{.866\textwidth}\small
\noindent\textbf{Abstract.}
Should a quantum runtime vary the execution method across measurement groups, across circuits, or both? We estimate the normalised intrablock energy of a transverse-field Ising model from $ZZ$ correlations and $X$ magnetisation. On 256 simulated 12-qubit circuits at one nominal second each, a forecast-based choice between two recipe pairs reduced the average root mean squared error (RMSE) across circuits by \val{Source}\% relative to a selector over 32 homogeneous pairs and by \val{Fixed}\% relative to the best fixed pair among 64. Both comparisons used the original cut estimator without bias subtraction. In a retrospective analysis at zero subtraction, refining that estimator made one mixed pair sufficient for every source circuit. At its archived counts it beat each alternative even with continuous time allocation available to its rivals. Its mean RMSE was \val{NewRelax}\% below the circuit-wise homogeneous bound. At archived counts the same pair attained every minimum in only one of four transfer settings. Full forecast bias subtraction favoured a direct pair on average on the source panel. Measurements in two selected Kingston families give directional evidence with intervals spanning zero.

\end{minipage}\end{center}\vspace{5pt}
}]
\section{Introduction}
Suppose a calculation returns a single number built from nearest-neighbour correlations and transverse magnetisation. The correlations can be measured together in the computational basis. The transverse terms require a different measurement basis. A compiler might reduce the error of the first measurement by cutting a few costly interactions. For the second, removing gates outside the relevant causal cones might already suffice. Should a scheduler still impose the same execution mode on both?

There is a further choice even if the mixed implementation looks attractive. A laboratory could keep the same pair of recipes for every circuit. Throughout this paper, \emph{fixed} means that the identities of the two recipes stay the same across a panel. The compiler and the integer allocation of attempts may still adapt to each circuit and budget. A circuit-dependent rule must justify its extra forecasting and compilation against this inexpensive alternative. A comparison with a policy confined to homogeneous execution leaves that question open.

These decisions also depend on how a measurement record is turned into an estimate. A branch that contributes zero in expectation can still contribute substantial sampling noise. A signed bias forecast used to choose a circuit can also be subtracted from the measured value. Either change can alter the ranking of the available plans.

We separate the value of mixing execution modes within a circuit from the value of switching recipes between circuits. We evaluate a frozen dispatch rule, then ask retrospectively how much of its advantage survives a change of estimator. We hold physical allocations fixed across estimators and, in a second comparison, let each rival reallocate time. This yields a sufficient condition for dispensing with recipe selection even when the runtime still needs to allocate measurements for every circuit.

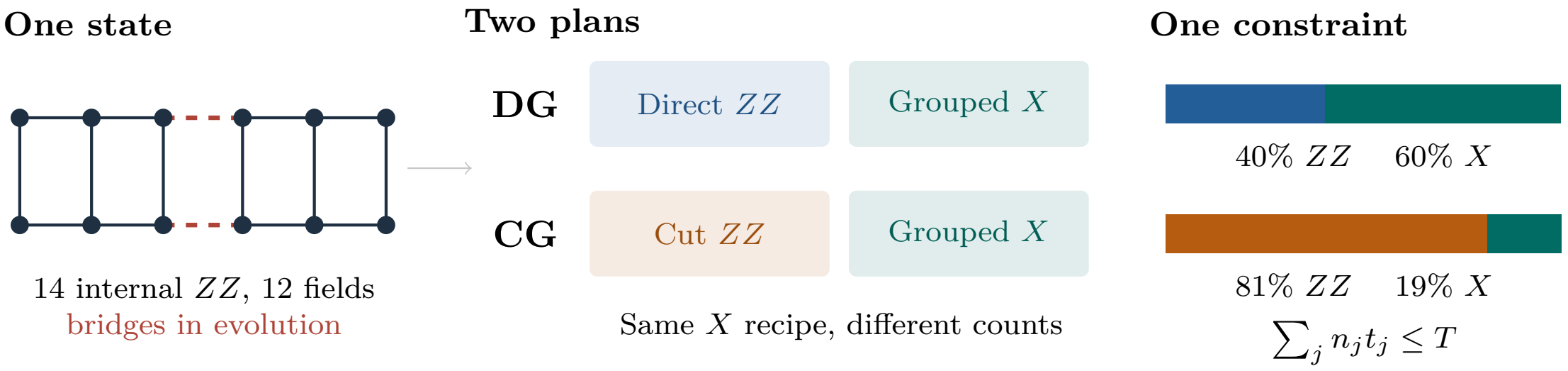
\begin{figure*}[t]
\centering\begin{tikzpicture}[x=1cm,y=1cm,font=\rmfamily\footnotesize]

\node[anchor=west,font=\rmfamily\bfseries\small] at (0,3.2) {One state};
\node[anchor=west,font=\rmfamily\bfseries\small] at (4.3,3.2) {Two plans};
\node[anchor=west,font=\rmfamily\bfseries\small] at (10.7,3.2) {One constraint};
\draw[ink,thick] (0.28,1.32)--++(0,1);\draw[ink,thick] (0.9500000000000001,1.32)--++(0,1);\draw[ink,thick] (1.62,1.32)--++(0,1);\draw[ink,thick] (0.28,1.32)--++(1.34,0);\draw[ink,thick] (0.28,2.32)--++(1.34,0);\draw[ink,thick] (2.3600000000000003,1.32)--++(0,1);\draw[ink,thick] (3.0300000000000002,1.32)--++(0,1);\draw[ink,thick] (3.7,1.32)--++(0,1);\draw[ink,thick] (2.3600000000000003,1.32)--++(1.34,0);\draw[ink,thick] (2.3600000000000003,2.32)--++(1.34,0);\draw[redink,dashed,very thick] (1.62,1.32)--(2.36,1.32);\draw[redink,dashed,very thick] (1.62,2.32)--(2.36,2.32);\fill[ink] (0.28,1.32) circle (.085);\fill[ink] (0.28,2.32) circle (.085);\fill[ink] (0.9500000000000001,1.32) circle (.085);\fill[ink] (0.9500000000000001,2.32) circle (.085);\fill[ink] (1.62,1.32) circle (.085);\fill[ink] (1.62,2.32) circle (.085);\fill[ink] (2.3600000000000003,1.32) circle (.085);\fill[ink] (2.3600000000000003,2.32) circle (.085);\fill[ink] (3.0300000000000002,1.32) circle (.085);\fill[ink] (3.0300000000000002,2.32) circle (.085);\fill[ink] (3.7,1.32) circle (.085);\fill[ink] (3.7,2.32) circle (.085);
\node[align=center] at (2,.54) {14 internal $ZZ$, 12 fields\\\textcolor{redink}{bridges in evolution}};
\draw[gray!45,->] (3.9,1.85)--(4.5,1.85);
\node[font=\rmfamily\bfseries] at (5,2.45) {DG};\node[rounded corners=2pt,fill=blueink!12,text=blueink!85!black,minimum width=2.24cm,minimum height=.8cm] at (6.72,2.45) {Direct $ZZ$};\node[rounded corners=2pt,fill=teal!12,text=teal!85!black,minimum width=2.24cm,minimum height=.8cm] at (9.14,2.45) {Grouped $X$};\fill[blueink] (10.98,2.27) rectangle ++(1.4876786034828309,.36);\fill[teal] (12.467678603482831,2.27) rectangle ++(2.2023213965171693,.36);\node at (12.83,1.9700000000000002) {40\% $ZZ$ \quad 60\% $X$};\node[font=\rmfamily\bfseries] at (5,1.24) {CG};\node[rounded corners=2pt,fill=orangeink!12,text=orangeink!85!black,minimum width=2.24cm,minimum height=.8cm] at (6.72,1.24) {Cut $ZZ$};\node[rounded corners=2pt,fill=teal!12,text=teal!85!black,minimum width=2.24cm,minimum height=.8cm] at (9.14,1.24) {Grouped $X$};\fill[orangeink] (10.98,1.06) rectangle ++(3.0020147813512525,.36);\fill[teal] (13.982014781351253,1.06) rectangle ++(0.6879852186487475,.36);\node at (12.83,0.76) {81\% $ZZ$ \quad 19\% $X$};\node at (7.95,.37) {Same $X$ recipe, different counts};\node at (12.83,.22) {$\sum_j n_j t_j\le T$};\end{tikzpicture}
\unskip
\caption{Two plans for Eq.~\eqref{eq:local}. The first letter denotes direct (D) or cut (C) execution for $ZZ$. Both plans use grouped direct measurements (G) for $X$. Dashed edges join the ladders. Bars show rounded shares of occupied time for the first source circuit at one second.}\label{fig:plan}
\end{figure*}

\section{Related work}
\paragraph{What should be cut?}
Ebi, Nishio and Satoh compare intact and cut estimates under a shot budget and derive a crossover using a gate-count noise model \cite[Sec.~III and App.~B]{ebi2026}. Their example includes $ZZ$ and $X$ in the target. The cut is chosen for the circuit. Howe et al.\ allow an empty cut set and account for observable support in partitioning \cite[Alg.~2]{howePartition2026}. Their scheduler compares intact execution, partitioning and deferral at the job level \cite[Alg.~3]{howeSchedule2026}. Noise-aware cut selection, state-dependent cutting and backend orchestration provide further ways to choose implementations \cite{pal2026,li2025,nasq2026}. Our decision concerns which measurements of the \emph{same} quantity should incur a cut.

\paragraph{How should measurements share resources?}
ShotQC optimises shot allocation and reconstruction for wire cuts \cite[Eq.~(4.21)]{shotqc2026}. Rotation-inspired circuit cut optimisation exploits vanishing Pauli expectations in a rotated basis \cite{ricco2022}. Grouping under noise and pruning via causal support can reduce the cost of direct measurement \cite{galic2025,lee2026,eddins2024,nguyen2026}. Our sensitivity analysis tests ideal support separately for each terminal term and each orientation of a gate-cut branch. We do not claim priority for this pruning technique. Chatterjee et al.\ assign measurement groups, including two Ising groups, to different regions \cite[Secs.~III and V]{chatterjee2026}. Losada et al.\ discuss allocation across heterogeneous processors \cite[Sec.~3.2]{losada2026}. Observable-level benchmarks motivate reporting errors for different groups as well as the aggregate \cite{niu2025,sierra2026}. In the two-action comparison we hold the direct $X$ recipe fixed and vary the implementation of $ZZ$.

\paragraph{When does the gain repay sampling noise?}
Cai gives an explicit sample-count crossover and a framework for mitigation costs \cite{caiSymmetry2021,caiFramework2023}. Scavino treats aggregate bias and covariance for commuting terms \cite[Sec.~VI]{scavino2026}. Babukhin and Pogosov derive duration-weighted allocation and a risk curve with the same dependence on time for extrapolation \cite[Eqs.~(25)--(28) and (48)]{babukhin2026}. Clifford data regression learns a relation between noisy and ideal expectation values from training circuits \cite{czarnik2021}. Here an existing predictor supplies an additive correction from circuit and schedule features before any target measurement. The question is how the choice of estimator changes the gain attributable to scheduling under a shared budget.

\section{One target, two implementations}
\subsection{The decision at dispatch}
Let $E$ contain the internal edges $I$ of two ladders and the bridges between them. For $Z_e=Z_u Z_v$ on $e=(u,v)$, use the transverse-field Ising Hamiltonian
$H=-\sum_{e\in E}J_e Z_e-\sum_i h_i X_i$.
From $|+\rangle^{\otimes n}$ each layer applies all $ZZ$ rotations, then the transverse rotations, at a common step $\Delta$. We estimate the \emph{normalised intrablock energy}
\begin{equation}\label{eq:local}
 \Local=\frac12-\frac{\sum_{e\in I}J_e\langle Z_e\rangle+
 \sum_i h_i\langle X_i\rangle}{2(\sum_{e\in I}|J_e|+\sum_i|h_i|)}.
\end{equation}
The bridges affect the state. The intrablock Hamiltonian $H_{\rm intra}$ retains the interactions within each ladder and all on-site fields. If $W$ is the sum of their absolute coefficients, then $|\langle H_{\rm intra}\rangle|\le W$ because each Pauli expectation lies in $[-1,1]$. The shift and scaling therefore give $\Local\in[0,1]$. At $n=12$ the sum contains 14 internal edges and 12 field terms.

A \emph{recipe} specifies compilation, measurement and reconstruction. In a pair we name the $ZZ$ recipe first and the $X$ recipe second (Fig.~\ref{fig:plan}). DG combines a direct low-error layout (D) with direct grouped causal cones (G). CG replaces D with a cut recipe (C) using a two-fragment quasiprobability decomposition (QPD) of the bridge rotations and a specialised preparation for the initial disjoint bridges. DD and CC repeat the respective recipe on both groups. All plans target the same ideal expectation.

A stream produces a scalar score per logical attempt. We use a QPD based on rotations and measurements \cite[Sec.~II.B]{mitarai2021}. For a direct stream this is a weighted sum of eigenvalues from one bit string. For a cut stream the two fragments share a random branch. Its probability is proportional to the absolute coefficient on the retained support. The joint score includes the normalisation, coefficient sign, preparation and intermediate measurement signs, and eligible terminal terms (Supplement S2). The two physical executions form one statistical unit.

\subsection{Predicting the error of the sum}
Write $b_Z,b_X$ for group means minus ideal contributions and $v_j$ for the variance of a complete attempt in stream $j$. Each $v_j$ includes covariance between jointly measured terms. For independent streams of independent attempts, the root mean squared error (RMSE) of plan $p$ with counts $n_j$ is
\begin{equation}\label{eq:risk}
 \begin{aligned}
 R_p(n)^2&=(b_{Z,p}+b_{X,p})^2+\sum_j v_{j,p}/n_j,\\
 1&\le n_j\le m_j,\qquad \sum_j n_jt_{j,p}\le T .
 \end{aligned}
\end{equation}
The count cap is $m_j=100{,}000$. The scheduled time $t_j$ includes repeat delays and sums both fragments for a cut attempt. $T$ measures nominal occupancy. Queue latency, classical compilation and service overhead require separate accounting.

We forecast signed group biases and stream variances with frozen ridge regressions from 96 earlier circuits. Logical features summarise the weights, bridge count and evolution. They omit the adjacency matrix. Moving a bridge while retaining its weight leaves the logical features unchanged. The two graphs in our transfer test therefore differ at the input to the predictor only through their compiled plans. Physical features describe scheduled time, error proxy, coefficient bounds, variance proxies, native gate counts and group size. For each recipe and basis we predict one group bias and a log correction to each stream variance proxy. Training standardisation and clipping to the training response range are fixed. The decision sees schedules and predicted moments. It receives neither the ideal expectation (K0) nor the evaluation noise model's output moments (K1). S3 specifies the transformations and checks on the stored coefficients.

Even when the two plans have the same $X$ bias, its contribution to their difference in squared biases is $2 b_X(b_{Z,\rm DG}-b_{Z,\rm CG})$. The $X$ streams also contribute to the variance cost through their durations and attempt variances. Those quantities affect the allocation of $T$. Dropping $X$ from the decision thus changes both terms of the comparison. Whether that change matters in practice is an empirical question.

\subsection{Integer choice and a continuous shortcut}
The two-pair selector (TWO) compares forecast RMSE after allocating counts for both pairs. The threshold rule (THR) first relaxes integrality and count limits. By Cauchy--Schwarz,
\begin{equation}\label{eq:bound}
 \sum_j v_j/n_j \ \ge\ \frac{(\sum_j\sqrt{v_j t_j})^2}{\sum_j n_jt_j}
 \ \ge\ \frac{(\sum_j\sqrt{v_jt_j})^2}{T}.
\end{equation}
For positive variances the unrestricted allocation has $n_j\propto\sqrt{v_j/t_j}$. With forecast moments write $B_p=(\widehat b_{Z,p}+\widehat b_{X,p})^2$ and $A_p=(\sum_j\sqrt{\widehat v_{j,p}t_{j,p}})^2$. The curves $B_p+A_p/T$ intersect at
\[
 T^*=\frac{A_{\rm CG}-A_{\rm DG}}{B_{\rm DG}-B_{\rm CG}}
\]
when the denominator is nonzero and the ratio is positive. A useful switch further requires both plans to be feasible. When the curves cross, the pair with lower $A$ wins at short times and the one with lower $B$ at long times. Comparing the curves directly also covers parallel curves and a reversed switch.

\par\medskip\noindent\begin{minipage}{\linewidth}\small
\hrule\smallskip
\textbf{Algorithm 1. TWO (allocate both)}\par
\begin{enumerate}\compactitems
\item Discard pairs with $\sum_j t_j>T$.
\item For each feasible pair, allocate integer counts under $T$ using $\widehat v,t,m$. Evaluate its predicted RMSE at these counts using Eq.~\eqref{eq:risk}.
\item Return the lower-risk pair and its counts.
\end{enumerate}
\smallskip\hrule\smallskip
\textbf{Algorithm 2. THR (choose first)}\par
\begin{enumerate}\compactitems
\item Apply the same feasibility screen.
\item Compute $A,B$ per feasible pair and select the pair with smaller $\sqrt{B+A/T}$.
\item Allocate once for that pair and return the counts.
\end{enumerate}
\smallskip\hrule
\end{minipage}\par\medskip
Both rules prefer DG within $10^{-12}$ RMSE of the minimum and return infeasible for an empty set. THR replaces one of two allocation calls with a linear pass over streams. Both still require the candidate descriptors. The allocator enumerates two-stream choices and uses a discrete dual certificate and feasible refinement for more streams. A residual gap precludes claiming exact optimality. S3 describes the allocation procedure.

\blocktitle{A worked decision.}
For the first eligible circuit in lexicographic order (000) of the two-layer, two-bridge budget study, the forecast biases for $ZZ$ are 0.01941 (DG) and 0.01272 (CG). Both have an $X$ bias of 0.00495. The continuous curves cross at \val{Cross}~s. At one second both rules select CG. Its higher sampling cost is offset by its smaller bias. The two forecasts at integer counts are 0.02458 and 0.02042. Despite the common $X$ recipe, DG assigns it 2,298 attempts and CG only 718. Supplement S3 gives the forecasts and allocations for each stream.
\section{Evaluation design}
\paragraph{Comparators and scope.}
Four direct and four cut recipes are available for each group. The 32-pair uniform-mode menu (U32) permits different recipes within one mode, giving $4^2+4^2$ ordered pairs. It contains DG. The hybrid menu (H64) admits all $8^2$ pairs. Both selectors minimise forecast risk at the respective assigned counts. A fixed pair specifies both recipe identities across circuits at a given budget and for a stated estimator. Compiled schedules, branch weights, forecasts and integer counts may vary with the circuit. Distinct names can compile to identical schedules. Allocation precedes execution. We identify the best constant retrospectively using evaluation moments.

We compare TWO with the implemented U32 selector, with the minimum evaluated risk among its 32 allocations on each circuit, and with a continuous lower bound. Write $\ell_{ip}(T)$ for the optimistic RMSE from Eq.~\eqref{eq:bound} including squared bias for circuit $i$ and recipe pair $p$. Averaging before or after minimisation answers different questions.
\begin{equation}\label{eq:classes}
\begin{aligned}
 L_{32} &= \frac1N\sum_i\min_{p\in\mathrm{U32}}\ell_{ip}(T),\\
 \fixbound &=\min_{p\in\mathrm{H64}}\frac1N\sum_i\ell_{ip}(T).
\end{aligned}
\end{equation}
The first allows a different homogeneous pair on each circuit. The second allows any mixed or homogeneous pair but fixes its identity across the panel at each budget. Both relax allocation separately for each circuit. We compare them with $U$, the mean upper risk endpoint for TWO at its actual counts. The second comparison is retrospective. The bounds apply only to these recipes, moments and independent streams (S3).

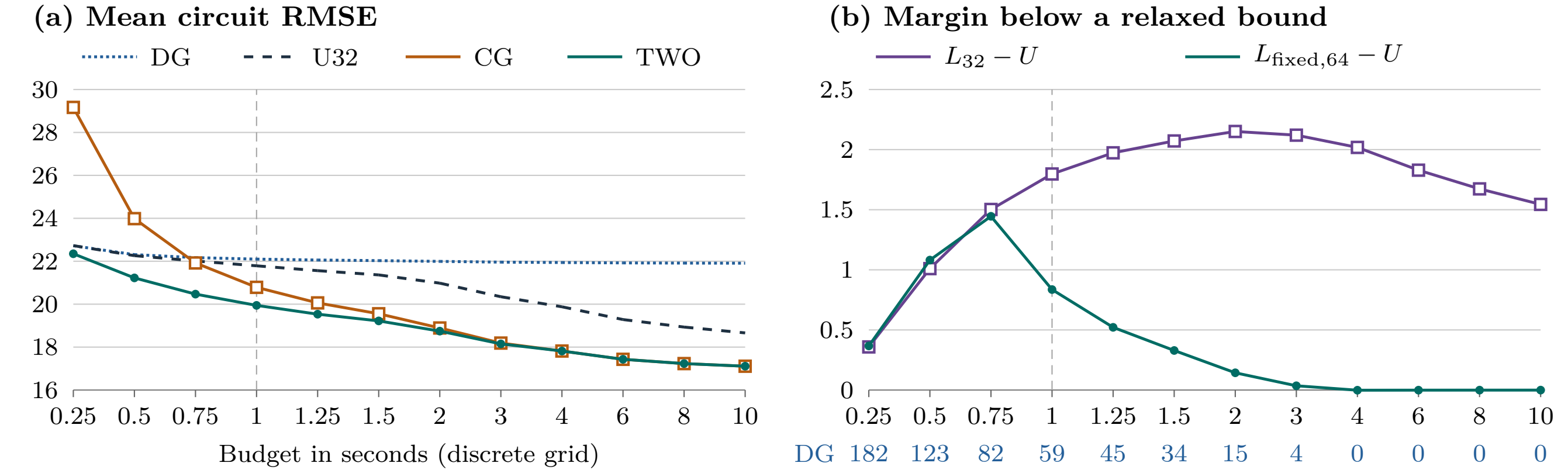
\begin{figure*}[t]
\centering\begin{tikzpicture}[x=1cm,y=1cm,font=\footnotesize]
\node[inner sep=1pt,anchor=west,font=\small] at (0.1400,5.0000) {\textbf{(a) Mean circuit RMSE}};
\node[inner sep=1pt,anchor=east] at (0.5100,0.8000) {16};
\draw[black!50] (0.6400,0.8000)--(8.2410,0.8000);
\node[inner sep=1pt,anchor=east] at (0.5100,1.2857) {18};
\draw[black!20,thin] (0.6400,1.2857)--(8.2410,1.2857);
\node[inner sep=1pt,anchor=east] at (0.5100,1.7714) {20};
\draw[black!20,thin] (0.6400,1.7714)--(8.2410,1.7714);
\node[inner sep=1pt,anchor=east] at (0.5100,2.2571) {22};
\draw[black!20,thin] (0.6400,2.2571)--(8.2410,2.2571);
\node[inner sep=1pt,anchor=east] at (0.5100,2.7429) {24};
\draw[black!20,thin] (0.6400,2.7429)--(8.2410,2.7429);
\node[inner sep=1pt,anchor=east] at (0.5100,3.2286) {26};
\draw[black!20,thin] (0.6400,3.2286)--(8.2410,3.2286);
\node[inner sep=1pt,anchor=east] at (0.5100,3.7143) {28};
\draw[black!20,thin] (0.6400,3.7143)--(8.2410,3.7143);
\node[inner sep=1pt,anchor=east] at (0.5100,4.2000) {30};
\draw[black!20,thin] (0.6400,4.2000)--(8.2410,4.2000);
\draw[black!35,densely dashed] (2.7130,0.8000)--(2.7130,4.2000);
\draw[black!60] (0.6400,0.8000)--(0.6400,0.7200);
\node[inner sep=1pt,] at (0.6400,0.5100) {0.25};
\draw[black!60] (1.3310,0.8000)--(1.3310,0.7200);
\node[inner sep=1pt,] at (1.3310,0.5100) {0.5};
\draw[black!60] (2.0220,0.8000)--(2.0220,0.7200);
\node[inner sep=1pt,] at (2.0220,0.5100) {0.75};
\draw[black!60] (2.7130,0.8000)--(2.7130,0.7200);
\node[inner sep=1pt,] at (2.7130,0.5100) {1};
\draw[black!60] (3.4040,0.8000)--(3.4040,0.7200);
\node[inner sep=1pt,] at (3.4040,0.5100) {1.25};
\draw[black!60] (4.0950,0.8000)--(4.0950,0.7200);
\node[inner sep=1pt,] at (4.0950,0.5100) {1.5};
\draw[black!60] (4.7860,0.8000)--(4.7860,0.7200);
\node[inner sep=1pt,] at (4.7860,0.5100) {2};
\draw[black!60] (5.4770,0.8000)--(5.4770,0.7200);
\node[inner sep=1pt,] at (5.4770,0.5100) {3};
\draw[black!60] (6.1680,0.8000)--(6.1680,0.7200);
\node[inner sep=1pt,] at (6.1680,0.5100) {4};
\draw[black!60] (6.8590,0.8000)--(6.8590,0.7200);
\node[inner sep=1pt,] at (6.8590,0.5100) {6};
\draw[black!60] (7.5500,0.8000)--(7.5500,0.7200);
\node[inner sep=1pt,] at (7.5500,0.5100) {8};
\draw[black!60] (8.2410,0.8000)--(8.2410,0.7200);
\node[inner sep=1pt,] at (8.2410,0.5100) {10};
\node[inner sep=1pt,] at (4.4405,0.0600) {Budget in seconds (discrete grid)};
\draw[blueink,densely dotted,line width=.93pt] (0.7400,4.5700)--(1.3600,4.5700);
\node[inner sep=1pt,anchor=west] at (1.4700,4.5700) {DG};
\draw[blueink,densely dotted,line width=.93pt] (0.6400,2.4322)--(1.3310,2.3319);
\draw[blueink,densely dotted,line width=.93pt] (1.3310,2.3319)--(2.0220,2.2981);
\draw[blueink,densely dotted,line width=.93pt] (2.0220,2.2981)--(2.7130,2.2811);
\draw[blueink,densely dotted,line width=.93pt] (2.7130,2.2811)--(3.4040,2.2708);
\draw[blueink,densely dotted,line width=.93pt] (3.4040,2.2708)--(4.0950,2.2640);
\draw[blueink,densely dotted,line width=.93pt] (4.0950,2.2640)--(4.7860,2.2555);
\draw[blueink,densely dotted,line width=.93pt] (4.7860,2.2555)--(5.4770,2.2469);
\draw[blueink,densely dotted,line width=.93pt] (5.4770,2.2469)--(6.1680,2.2426);
\draw[blueink,densely dotted,line width=.93pt] (6.1680,2.2426)--(6.8590,2.2383);
\draw[blueink,densely dotted,line width=.93pt] (6.8590,2.2383)--(7.5500,2.2362);
\draw[blueink,densely dotted,line width=.93pt] (7.5500,2.2362)--(8.2410,2.2349);
\draw[ink,dashed,line width=.93pt] (2.5700,4.5700)--(3.1900,4.5700);
\node[inner sep=1pt,anchor=west] at (3.3000,4.5700) {U32};
\draw[ink,dashed,line width=.93pt] (0.6400,2.4341)--(1.3310,2.3203);
\draw[ink,dashed,line width=.93pt] (1.3310,2.3203)--(2.0220,2.2601);
\draw[ink,dashed,line width=.93pt] (2.0220,2.2601)--(2.7130,2.2053);
\draw[ink,dashed,line width=.93pt] (2.7130,2.2053)--(3.4040,2.1507);
\draw[ink,dashed,line width=.93pt] (3.4040,2.1507)--(4.0950,2.1024);
\draw[ink,dashed,line width=.93pt] (4.0950,2.1024)--(4.7860,2.0092);
\draw[ink,dashed,line width=.93pt] (4.7860,2.0092)--(5.4770,1.8555);
\draw[ink,dashed,line width=.93pt] (5.4770,1.8555)--(6.1680,1.7418);
\draw[ink,dashed,line width=.93pt] (6.1680,1.7418)--(6.8590,1.5974);
\draw[ink,dashed,line width=.93pt] (6.8590,1.5974)--(7.5500,1.5124);
\draw[ink,dashed,line width=.93pt] (7.5500,1.5124)--(8.2410,1.4464);
\draw[orangeink,solid,line width=.93pt] (4.4000,4.5700)--(5.0200,4.5700);
\node[inner sep=1pt,anchor=west] at (5.1300,4.5700) {CG};
\draw[orangeink,solid,line width=.93pt] (0.6400,3.9975)--(1.3310,2.7391);
\draw[orangeink,solid,line width=.93pt] (1.3310,2.7391)--(2.0220,2.2377);
\draw[orangeink,solid,line width=.93pt] (2.0220,2.2377)--(2.7130,1.9620);
\draw[orangeink,solid,line width=.93pt] (2.7130,1.9620)--(3.4040,1.7858);
\draw[orangeink,solid,line width=.93pt] (3.4040,1.7858)--(4.0950,1.6629);
\draw[orangeink,solid,line width=.93pt] (4.0950,1.6629)--(4.7860,1.5020);
\draw[orangeink,solid,line width=.93pt] (4.7860,1.5020)--(5.4770,1.3313);
\draw[orangeink,solid,line width=.93pt] (5.4770,1.3313)--(6.1680,1.2413);
\draw[orangeink,solid,line width=.93pt] (6.1680,1.2413)--(6.8590,1.1477);
\draw[orangeink,solid,line width=.93pt] (6.8590,1.1477)--(7.5500,1.0992);
\draw[orangeink,solid,line width=.93pt] (7.5500,1.0992)--(8.2410,1.0696);
\draw[draw=orangeink,fill=white,line width=.8pt] (0.5780,3.9355) rectangle ++(.124,.124);
\draw[draw=orangeink,fill=white,line width=.8pt] (1.2690,2.6771) rectangle ++(.124,.124);
\draw[draw=orangeink,fill=white,line width=.8pt] (1.9600,2.1757) rectangle ++(.124,.124);
\draw[draw=orangeink,fill=white,line width=.8pt] (2.6510,1.9000) rectangle ++(.124,.124);
\draw[draw=orangeink,fill=white,line width=.8pt] (3.3420,1.7238) rectangle ++(.124,.124);
\draw[draw=orangeink,fill=white,line width=.8pt] (4.0330,1.6009) rectangle ++(.124,.124);
\draw[draw=orangeink,fill=white,line width=.8pt] (4.7240,1.4400) rectangle ++(.124,.124);
\draw[draw=orangeink,fill=white,line width=.8pt] (5.4150,1.2693) rectangle ++(.124,.124);
\draw[draw=orangeink,fill=white,line width=.8pt] (6.1060,1.1793) rectangle ++(.124,.124);
\draw[draw=orangeink,fill=white,line width=.8pt] (6.7970,1.0857) rectangle ++(.124,.124);
\draw[draw=orangeink,fill=white,line width=.8pt] (7.4880,1.0372) rectangle ++(.124,.124);
\draw[draw=orangeink,fill=white,line width=.8pt] (8.1790,1.0076) rectangle ++(.124,.124);
\draw[teal,solid,line width=.93pt] (6.2300,4.5700)--(6.8500,4.5700);
\node[inner sep=1pt,anchor=west] at (6.9600,4.5700) {TWO};
\draw[teal,solid,line width=.93pt] (0.6400,2.3418)--(1.3310,2.0687);
\draw[teal,solid,line width=.93pt] (1.3310,2.0687)--(2.0220,1.8851);
\draw[teal,solid,line width=.93pt] (2.0220,1.8851)--(2.7130,1.7577);
\draw[teal,solid,line width=.93pt] (2.7130,1.7577)--(3.4040,1.6581);
\draw[teal,solid,line width=.93pt] (3.4040,1.6581)--(4.0950,1.5821);
\draw[teal,solid,line width=.93pt] (4.0950,1.5821)--(4.7860,1.4665);
\draw[teal,solid,line width=.93pt] (4.7860,1.4665)--(5.4770,1.3222);
\draw[teal,solid,line width=.93pt] (5.4770,1.3222)--(6.1680,1.2413);
\draw[teal,solid,line width=.93pt] (6.1680,1.2413)--(6.8590,1.1477);
\draw[teal,solid,line width=.93pt] (6.8590,1.1477)--(7.5500,1.0992);
\draw[teal,solid,line width=.93pt] (7.5500,1.0992)--(8.2410,1.0696);
\fill[teal] (0.6400,2.3418) circle (.049);
\fill[teal] (1.3310,2.0687) circle (.049);
\fill[teal] (2.0220,1.8851) circle (.049);
\fill[teal] (2.7130,1.7577) circle (.049);
\fill[teal] (3.4040,1.6581) circle (.049);
\fill[teal] (4.0950,1.5821) circle (.049);
\fill[teal] (4.7860,1.4665) circle (.049);
\fill[teal] (5.4770,1.3222) circle (.049);
\fill[teal] (6.1680,1.2413) circle (.049);
\fill[teal] (6.8590,1.1477) circle (.049);
\fill[teal] (7.5500,1.0992) circle (.049);
\fill[teal] (8.2410,1.0696) circle (.049);
\node[inner sep=1pt,anchor=west,font=\small] at (9.1400,5.0000) {\textbf{(b) Margin below a relaxed bound}};
\node[inner sep=1pt,anchor=east] at (9.5100,0.8000) {0};
\draw[black!50] (9.6400,0.8000)--(17.2410,0.8000);
\node[inner sep=1pt,anchor=east] at (9.5100,1.4800) {0.5};
\draw[black!20,thin] (9.6400,1.4800)--(17.2410,1.4800);
\node[inner sep=1pt,anchor=east] at (9.5100,2.1600) {1};
\draw[black!20,thin] (9.6400,2.1600)--(17.2410,2.1600);
\node[inner sep=1pt,anchor=east] at (9.5100,2.8400) {1.5};
\draw[black!20,thin] (9.6400,2.8400)--(17.2410,2.8400);
\node[inner sep=1pt,anchor=east] at (9.5100,3.5200) {2};
\draw[black!20,thin] (9.6400,3.5200)--(17.2410,3.5200);
\node[inner sep=1pt,anchor=east] at (9.5100,4.2000) {2.5};
\draw[black!20,thin] (9.6400,4.2000)--(17.2410,4.2000);
\draw[black!35,densely dashed] (11.7130,0.8000)--(11.7130,4.2000);
\draw[black!60] (9.6400,0.8000)--(9.6400,0.7200);
\node[inner sep=1pt,] at (9.6400,0.5100) {0.25};
\node[inner sep=1pt,text=blueink] at (9.6400,0.0850) {182};
\draw[black!60] (10.3310,0.8000)--(10.3310,0.7200);
\node[inner sep=1pt,] at (10.3310,0.5100) {0.5};
\node[inner sep=1pt,text=blueink] at (10.3310,0.0850) {123};
\draw[black!60] (11.0220,0.8000)--(11.0220,0.7200);
\node[inner sep=1pt,] at (11.0220,0.5100) {0.75};
\node[inner sep=1pt,text=blueink] at (11.0220,0.0850) {82};
\draw[black!60] (11.7130,0.8000)--(11.7130,0.7200);
\node[inner sep=1pt,] at (11.7130,0.5100) {1};
\node[inner sep=1pt,text=blueink] at (11.7130,0.0850) {59};
\draw[black!60] (12.4040,0.8000)--(12.4040,0.7200);
\node[inner sep=1pt,] at (12.4040,0.5100) {1.25};
\node[inner sep=1pt,text=blueink] at (12.4040,0.0850) {45};
\draw[black!60] (13.0950,0.8000)--(13.0950,0.7200);
\node[inner sep=1pt,] at (13.0950,0.5100) {1.5};
\node[inner sep=1pt,text=blueink] at (13.0950,0.0850) {34};
\draw[black!60] (13.7860,0.8000)--(13.7860,0.7200);
\node[inner sep=1pt,] at (13.7860,0.5100) {2};
\node[inner sep=1pt,text=blueink] at (13.7860,0.0850) {15};
\draw[black!60] (14.4770,0.8000)--(14.4770,0.7200);
\node[inner sep=1pt,] at (14.4770,0.5100) {3};
\node[inner sep=1pt,text=blueink] at (14.4770,0.0850) {4};
\draw[black!60] (15.1680,0.8000)--(15.1680,0.7200);
\node[inner sep=1pt,] at (15.1680,0.5100) {4};
\node[inner sep=1pt,text=blueink] at (15.1680,0.0850) {0};
\draw[black!60] (15.8590,0.8000)--(15.8590,0.7200);
\node[inner sep=1pt,] at (15.8590,0.5100) {6};
\node[inner sep=1pt,text=blueink] at (15.8590,0.0850) {0};
\draw[black!60] (16.5500,0.8000)--(16.5500,0.7200);
\node[inner sep=1pt,] at (16.5500,0.5100) {8};
\node[inner sep=1pt,text=blueink] at (16.5500,0.0850) {0};
\draw[black!60] (17.2410,0.8000)--(17.2410,0.7200);
\node[inner sep=1pt,] at (17.2410,0.5100) {10};
\node[inner sep=1pt,text=blueink] at (17.2410,0.0850) {0};
\node[inner sep=1pt,anchor=east,text=blueink] at (9.3000,0.0850) {DG};
\draw[vio,solid,line width=.93pt] (9.7200,4.5700)--(10.3400,4.5700);
\node[inner sep=1pt,anchor=west] at (10.4500,4.5700) {$L_{32}-U$};
\draw[vio,solid,line width=.93pt] (9.6400,1.2878)--(10.3310,2.1737);
\draw[vio,solid,line width=.93pt] (10.3310,2.1737)--(11.0220,2.8428);
\draw[vio,solid,line width=.93pt] (11.0220,2.8428)--(11.7130,3.2442);
\draw[vio,solid,line width=.93pt] (11.7130,3.2442)--(12.4040,3.4837);
\draw[vio,solid,line width=.93pt] (12.4040,3.4837)--(13.0950,3.6178);
\draw[vio,solid,line width=.93pt] (13.0950,3.6178)--(13.7860,3.7252);
\draw[vio,solid,line width=.93pt] (13.7860,3.7252)--(14.4770,3.6835);
\draw[vio,solid,line width=.93pt] (14.4770,3.6835)--(15.1680,3.5449);
\draw[vio,solid,line width=.93pt] (15.1680,3.5449)--(15.8590,3.2874);
\draw[vio,solid,line width=.93pt] (15.8590,3.2874)--(16.5500,3.0757);
\draw[vio,solid,line width=.93pt] (16.5500,3.0757)--(17.2410,2.9002);
\draw[draw=vio,fill=white,line width=.8pt] (9.5780,1.2258) rectangle ++(.124,.124);
\draw[draw=vio,fill=white,line width=.8pt] (10.2690,2.1117) rectangle ++(.124,.124);
\draw[draw=vio,fill=white,line width=.8pt] (10.9600,2.7808) rectangle ++(.124,.124);
\draw[draw=vio,fill=white,line width=.8pt] (11.6510,3.1822) rectangle ++(.124,.124);
\draw[draw=vio,fill=white,line width=.8pt] (12.3420,3.4217) rectangle ++(.124,.124);
\draw[draw=vio,fill=white,line width=.8pt] (13.0330,3.5558) rectangle ++(.124,.124);
\draw[draw=vio,fill=white,line width=.8pt] (13.7240,3.6632) rectangle ++(.124,.124);
\draw[draw=vio,fill=white,line width=.8pt] (14.4150,3.6215) rectangle ++(.124,.124);
\draw[draw=vio,fill=white,line width=.8pt] (15.1060,3.4829) rectangle ++(.124,.124);
\draw[draw=vio,fill=white,line width=.8pt] (15.7970,3.2254) rectangle ++(.124,.124);
\draw[draw=vio,fill=white,line width=.8pt] (16.4880,3.0137) rectangle ++(.124,.124);
\draw[draw=vio,fill=white,line width=.8pt] (17.1790,2.8382) rectangle ++(.124,.124);
\draw[teal,solid,line width=.93pt] (13.2200,4.5700)--(13.8400,4.5700);
\node[inner sep=1pt,anchor=west] at (13.9500,4.5700) {$\fixbound-U$};
\draw[teal,solid,line width=.93pt] (9.6400,1.2990)--(10.3310,2.2703);
\draw[teal,solid,line width=.93pt] (10.3310,2.2703)--(11.0220,2.7653);
\draw[teal,solid,line width=.93pt] (11.0220,2.7653)--(11.7130,1.9368);
\draw[teal,solid,line width=.93pt] (11.7130,1.9368)--(12.4040,1.5093);
\draw[teal,solid,line width=.93pt] (12.4040,1.5093)--(13.0950,1.2475);
\draw[teal,solid,line width=.93pt] (13.0950,1.2475)--(13.7860,0.9951);
\draw[teal,solid,line width=.93pt] (13.7860,0.9951)--(14.4770,0.8482);
\draw[teal,solid,line width=.93pt] (14.4770,0.8482)--(15.1680,0.7980);
\draw[teal,solid,line width=.93pt] (15.1680,0.7980)--(15.8590,0.7987);
\draw[teal,solid,line width=.93pt] (15.8590,0.7987)--(16.5500,0.7990);
\draw[teal,solid,line width=.93pt] (16.5500,0.7990)--(17.2410,0.7992);
\fill[teal] (9.6400,1.2990) circle (.049);
\fill[teal] (10.3310,2.2703) circle (.049);
\fill[teal] (11.0220,2.7653) circle (.049);
\fill[teal] (11.7130,1.9368) circle (.049);
\fill[teal] (12.4040,1.5093) circle (.049);
\fill[teal] (13.0950,1.2475) circle (.049);
\fill[teal] (13.7860,0.9951) circle (.049);
\fill[teal] (14.4770,0.8482) circle (.049);
\fill[teal] (15.1680,0.7980) circle (.049);
\fill[teal] (15.8590,0.7987) circle (.049);
\fill[teal] (16.5500,0.7990) circle (.049);
\fill[teal] (17.2410,0.7992) circle (.049);
\end{tikzpicture}
\unskip
\caption{Time dependence on the same 256 circuits. (a) Mean circuit RMSE at the twelve evaluated budgets. (b) Each lower bound in Eq.~\eqref{eq:classes} minus $U$. Positive values favour TWO. Both vertical scales are in thousandths of the normalised energy. The row below (b) counts choices of DG out of 256. Budgets are equally spaced on the plot. Lines guide the eye. The comparison with a fixed pair is retrospective.}\label{fig:curves}
\end{figure*}

\paragraph{Circuits and devices.}
The source study used the IBM Kingston noise model from 15 April 2026. Graph A joins two six-site ladders with bridges $(2,6)$ and $(5,9)$ in zero-based indexing. Graph B moves the latter to $(3,11)$ with the same weight. We crossed both graphs with Kingston (K) and IBM Marrakesh (M, 26 February 2025). Device and calibration date therefore vary together.

\paragraph{Physical evaluation model.}
K0 is the ideal expectation of the finite circuit. For K1, we compute the noisy first and second moments of each compiled stream and use them in Eq.~\eqref{eq:risk}. A physical gate with reported error $e$ acts on a space of dimension $q$. After the ideal gate K1 replaces its active subsystem by the maximally mixed state with probability $qe/(q-1)$, preserving the reduced state of the other qubits. Virtual $Z$ rotations are ideal. Reset takes time and returns $|0\rangle$. Idle intervals introduce no additional channel. For terminal and intermediate readout, assignment probabilities $p_{10}=P(1|0)$ and $p_{01}=P(0|1)$ change a signed mean $z$ to
\[
  (1-p_{10}-p_{01})z+p_{01}-p_{10}.
\]
Kingston supplies an intermediate measurement duration. We use the ordinary readout duration for this operation on Marrakesh. Each reserved slot consumes its scheduled duration even on branches that omit the gate. We charge $250\,\mu\mathrm{s}$ of repeat delay per physical execution, twice per cut attempt. These choices define the modelled risks and occupancy. They exclude drift and correlated service delays. Supplement S2 gives the signed reconstruction and the treatment of conditional preparation.

\paragraph{Panels and inference.}
An initial pilot (V1) led to a retrospective search for two recipe pairs. An independent panel (V2) tested these choices. The source budget study (V3) used 256 fresh two-layer, two-bridge circuits to examine 12 budgets between 0.25 and 10 seconds. The threshold tests average the ten budgets other than 1 and 10 seconds within each circuit. For transfer (V4) we used the same 128 new parameter vectors in all four graph--device combinations. The only primary transfer contrast was implemented U32 minus TWO for Marrakesh on A at one second. The four cells are denoted KA, KB, MA and MB. Comparisons between cells use the matched vectors. Repeated budgets and evaluations of the same input on two devices do not enlarge the sample of independent circuits.

We average circuit RMSE, and report percentage gains as $100(1-\overline R_{\rm new}/\overline R_{\rm control})$. Positive differences favour the new rule. Paired bootstrap samples keep an entire circuit or matched vector together. For the budget and transfer studies we used 50,000 resamples and separate one-sided 0.001 and 0.999 quantiles of lower and upper numerical endpoints. A nominal superiority decision requires a mean gain of at least 0.0005 and a lower bound above 0.0002. To support adaptation, the rule must beat \emph{both} constant actions by at least 0.0002 with lower bounds above zero. These are study-specific thresholds. S4--S7 summarise the decision families. The protocols were frozen internally. Post hoc explanations are labelled separately.

\paragraph{Retrospective estimator controls.}
For the crossed comparisons we hold the integer allocation of \emph{each} pair fixed and change two aspects of reconstruction. First, the original eligibility mask treats both cross orientations of a bridge rotation alike. We test them separately, keeping the original branch probabilities for a score-only control or updating both scores and sampling support. Each changed pair replaces its predecessor. Second, for a signed bias forecast $f$ of the whole sum we use $Y_\lambda=Y-\lambda f$. Conditional on the forecast, the actual squared error in expectation is $(b-\lambda f)^2+V$, where $V$ is the variance of the final estimate. At $\lambda=1$ we subtract the entire forecast. Its error remains. We keep the old forecast even for changed masks as an explicit sensitivity assumption.

We distinguish keeping the original choices from reselecting on the original branch distribution with forecast risk squared $(1-\lambda)^2 f^2+\widehat V$. At $\lambda=1$ this proxy ignores prediction error. Neither rule sees test moments. For reference, we also compute the minimum with access to K1. Supplement S9 gives the joint controls, the five prespecified correction fractions and the descriptive paired intervals. A separate source-panel check relaxes the allocation constraint at zero subtraction. All these analyses reuse the test circuits and leave the original decisions intact.

\section{Results}
\subsection{What is gained by switching?}
Adding two mixed pairs to a narrow eight-pair menu reduced mean RMSE by \val{Pilot}\% in the initial pilot. On a new panel of 256 circuits (V2) TWO improved by \val{First}\% over U32 at one second. The two prespecified fixed-action tests also passed. The mean reductions were 0.000638 against CG and 0.001999 against DG. Each cleared 0.0002 with a positive one-sided lower bound. Incomplete coverage left the V2 cost comparison inconclusive (S5).

\begin{table}[tb]
\centering
\caption{Source budget study (V3), 256 circuits at one second. Gains compare each row with TWO. U32 minimum selects among the 32 archived homogeneous allocations per circuit using K1. The two bounds use continuous allocations and compare with $U$. Percentages use unrounded means.}\label{tab:core}
{\footnotesize\setlength{\tabcolsep}{4pt}\begin{tabular}{@{}lrrr@{}}\toprule Comparator & Mean RMSE & Difference & Gain\\\midrule U32 selector & 0.0217866 & 0.0018431 & 8.460\% \\
U32 minimum & 0.0217422 & 0.0017987 & 8.273\% \\
Fixed DG & 0.0220985 & 0.0021551 & 9.752\% \\
Fixed CG & 0.0207846 & 0.0008411 & 4.047\% \\
H64 selector & 0.0199435 & 0.0000000 & 0.000\% \\
TWO & 0.0199435 & --- & --- \\
\midrule $L_{32}$ & 0.0217406 & 0.0017972 & 8.266\% \\
$\fixbound$ & 0.0207793 & 0.0008359 & 4.023\%\\\bottomrule\end{tabular}}
\unskip
\end{table}

On a separate budget panel (Table~\ref{tab:core}), CG was the best of 64 constant pairs in retrospect. The reduction from CG to TWO accounts for \val{TShare}\% of the U32-to-TWO gain along this path. Of 59 departures from CG, 51 helped and eight hurt. The median paired difference was zero. Repeating the fixed-pair search in each bootstrap sample gave a descriptive 95\% interval of $[0.000560,0.001150]$ for fixed minus TWO. Against H64, TWO won nine times, lost nine times and tied 238 times. The largest absolute difference was 0.000873.

The minimum with archived counts and $L_{32}$ both give a rounded margin of 8.27\%. Only the latter permits ideal continuous reallocation. Its absolute margin had a one-sided lower bootstrap bound of 0.001546. On 193 of 256 circuits, the upper endpoint for TWO lay below the homogeneous lower bound for that circuit. Even the best \emph{fixed} pair under the relaxation left a mean gap of 0.000836 (4.02\%). Under these assumptions, changing only the allocation of one fixed pair cannot explain the full gain on this panel.

\subsection{Action quality and crossover accuracy}
The largest observed margin over $\fixbound$ was 6.595\% at 0.75~s. TWO chose DG on 82 circuits at that budget, 59 at one second and four at three seconds. At 4, 6, 8 and 10~s its choices and counts were identical to fixed CG. The small negative margins there reflect the continuous relaxation. These grid points do not locate a universal crossover.

THR and TWO chose the same action at all 3,072 circuit-budget points in Fig.~\ref{fig:curves}. Neither pair reached a count limit in its continuous forecast on this grid, so agreement here provides little evidence about binding limits. The rules matched the better K1 action at 2,980 points. Among the 177 circuits with one K1 switch on the grid, the predicted crossing fell in the correct interval only 100 times. Good decisions away from an intersection can coexist with a poorly located intersection.

Over the ten threshold budgets the best of eleven common rules used DG at the two shortest budgets ($j=2$), 0.25 and 0.5 seconds, then CG. THR improved on it by \val{BestTimeMean} (lower bound \val{BestTimeLo}). Its mean loss relative to the better K1 action was \val{RegretMean} (upper bound \val{RegretHi}). This comparison isolates the value of a circuit-dependent choice at fixed budgets. In a retrospective ablation, deciding with the $ZZ$ term alone changed only 51 of 2,560 choices and raised mean RMSE by 0.000021. These data offer limited support for requiring the more detailed rule.

\subsection{Menu and selection effects under transfer}
In the primary test on Marrakesh and graph A (MA), mean RMSE fell from 0.019447 for U32 to 0.017688 for TWO. The gain of \val{MAEffect} (\val{Primary}\%) had a one-sided lower bound of \val{MALower} and passed the planned test.

On 71 of 128 circuits U32 chose DD and TWO chose DG. Both kept $ZZ$ direct. The $X$ implementation and joint counts changed. Those circuits accounted for 58.12\% of the gain. The DG forecast and allocation were identical in both menus. DD was absent from TWO. This decomposition cannot isolate a causal effect of cutting or grouping.

Against fixed CG, TWO won on 35 circuits, lost on 59 and matched CG on 34. Larger wins produced a positive mean gain of \val{MAC} despite more losses. Its lower bound was $\val{MACLow}$, leaving adaptation unresolved. Against $L_{32}$ the margin was 0.000071. Even its upper one-sided bound of 0.000298 fell below the required 0.0005. The practical-margin test failed.
\begin{figure}[ht]
\centering\resizebox{\linewidth}{!}{\begin{tikzpicture}[x=1cm,y=1cm,font=\rmfamily\large]
\node[anchor=west,font=\rmfamily\bfseries\large] at (0,3.62) {KA};\fill[teal!19] (1.1260000000000001,3.16) rectangle ++(2.108,.92);\node at (2.18,3.62) {+8.98};\fill[teal!21] (3.306,3.16) rectangle ++(2.108,.92);\node at (4.36,3.62) {+10.21};\fill[teal!9] (5.486000000000001,3.16) rectangle ++(2.108,.92);\node at (6.540000000000001,3.62) {+2.33};\fill[teal!40] (7.666,3.16) rectangle ++(2.108,.92);\node at (8.72,3.62) {+22.04};\fill[black!5] (9.846,3.16) rectangle ++(2.108,.92);\node at (10.9,3.62) {0.00};\node at (13.42,3.62) {101/128};\node[anchor=west,font=\rmfamily\bfseries\large] at (0,2.6100000000000003) {MA};\fill[teal!19] (1.1260000000000001,2.1500000000000004) rectangle ++(2.108,.92);\node at (2.18,2.6100000000000003) {+9.05};\fill[teal!10] (3.306,2.1500000000000004) rectangle ++(2.108,.92);\node at (4.36,2.6100000000000003) {+2.86};\fill[teal!7] (5.486000000000001,2.1500000000000004) rectangle ++(2.108,.92);\node at (6.540000000000001,2.6100000000000003) {+1.00};\fill[teal!38] (7.666,2.1500000000000004) rectangle ++(2.108,.92);\node at (8.72,2.6100000000000003) {+20.76};\fill[teal!15] (9.846,2.1500000000000004) rectangle ++(2.108,.92);\node at (10.9,2.6100000000000003) {+6.52};\node at (13.42,2.6100000000000003) {34/128};\node[anchor=west,font=\rmfamily\bfseries\large] at (0,1.6) {KB};\fill[teal!17] (1.1260000000000001,1.1400000000000001) rectangle ++(2.108,.92);\node at (2.18,1.6) {+7.19};\fill[teal!44] (3.306,1.1400000000000001) rectangle ++(2.108,.92);\node at (4.36,1.6) {+24.29};\fill[black!5] (5.486000000000001,1.1400000000000001) rectangle ++(2.108,.92);\node at (6.540000000000001,1.6) {0.00};\fill[teal!12] (7.666,1.1400000000000001) rectangle ++(2.108,.92);\node at (8.72,1.6) {+4.07};\fill[teal!15] (9.846,1.1400000000000001) rectangle ++(2.108,.92);\node at (10.9,1.6) {+6.40};\node at (13.42,1.6) {128/128};\node[anchor=west,font=\rmfamily\bfseries\large] at (0,0.5899999999999999) {MB};\fill[teal!35] (1.1260000000000001,0.12999999999999984) rectangle ++(2.108,.92);\node at (2.18,0.5899999999999999) {+18.51};\fill[teal!46] (3.306,0.12999999999999984) rectangle ++(2.108,.92);\node at (4.36,0.5899999999999999) {+34.56};\fill[black!5] (5.486000000000001,0.12999999999999984) rectangle ++(2.108,.92);\node at (6.540000000000001,0.5899999999999999) {0.00};\fill[redink!35] (7.666,0.12999999999999984) rectangle ++(2.108,.92);\node at (8.72,0.5899999999999999) {-18.52};\fill[teal!19] (9.846,0.12999999999999984) rectangle ++(2.108,.92);\node at (10.9,0.5899999999999999) {+8.62};\node at (13.42,0.5899999999999999) {128/128};\node[font=\rmfamily\bfseries\large] at (2.18,4.48) {U32};\node[font=\rmfamily\bfseries\large] at (4.36,4.48) {DG};\node[font=\rmfamily\bfseries\large] at (6.540000000000001,4.48) {CG};\node[font=\rmfamily\bfseries\large] at (8.72,4.48) {CC};\node[font=\rmfamily\bfseries\large] at (10.9,4.48) {H64};\node[font=\rmfamily\bfseries\large] at (13.42,4.48) {CG calls};\end{tikzpicture}
}
\caption{One-second transfer, 128 paired vectors per cell. Entries give percentage reduction in mean RMSE of TWO relative to each column. Positive values favour TWO. Grey denotes a tie at display precision. K and M denote archived device models, A and B the interaction graphs. The last column counts uses of CG. }\label{fig:transfer}
\end{figure}

\paragraph{What changes when the bridge moves?}
The two graphs have the same degree multiset. Moving the second bridge reduces the number of four-cycles from five to four. It also changes which paths through the cut can contribute to the observable. Table~\ref{tab:topology} shows both the direct routing cost and the cut reconstruction cost. A single count of the cut gates would miss both effects.

\begin{table}[tb]
\centering
\caption{Physical differences for $ZZ$ on the 128 matched vectors. D1 is the direct recipe in DG. C is the cut recipe in CG. Controlled-$Z$ (CZ) counts are per attempt and sum both fragments for C. The first bridge is $(2,6)$.}\label{tab:topology}
{\footnotesize\setlength{\tabcolsep}{5pt}
\begin{tabular}{@{}lrr@{}}\toprule
Quantity & Graph A & Graph B\\\midrule
Second bridge & $(5,9)$ & $(3,11)$\\
D1 CZ gates, Kingston & 142 & 199\\
D1 CZ gates, Marrakesh & 163 & 202\\
C CZ gates, both models & 128 & 128\\
C histories out of 256 & 112 & 64\\
Median $\Gamma$ & 2.963 & 1.892\\
CG choices at 1 s, K / M & 101 / 34 & 128 / 128\\\bottomrule
\end{tabular}}
\unskip
\end{table}

For the two bridges let $u=2|\sin\theta_1|$ and $v=2|\sin\theta_2|$, with $\theta_k=-2J_k\Delta$. The two layers repeat these angles. At each of the four bridge slots, bit 0 selects the diagonal alternatives of the decomposition, whose absolute weights sum to one. Bit 1 selects the cross alternatives, with total absolute weight $u$ or $v$. A history survives if both blocks admit a Pauli path for the same measured term. On B the four retained codes give the masses $1,v^2,u^2,u^2v^2$. On A three additional codes contribute $uv$ each. Thus the normalisation of the sampled branch weights is
\begin{equation}\label{eq:gamma}
\begin{aligned}
 \Gamma_B&=(1+u^2)(1+v^2),\\
 \Gamma_A&=\Gamma_B+3uv .
\end{aligned}
\end{equation}
These identities depend on the archived masks and repeated angles. The first slot is the most significant bit. Reversing mask membership on A preserves $\Gamma_A$ but swaps code $0011$ for $1100$, replacing one set of 16 histories with another. Supplement S7 verifies the resulting error against the ideal $ZZ$ expectation. The higher direct gate count and smaller cut normalisation on B occur together. Their separate effects on risk remain unidentified.

At one second TWO always chose CG on B. On MB it improved by \val{Broad}\% over implemented U32. Yet CC, a homogeneous pair available to U32, had \val{Alternative}\% lower mean RMSE than TWO. This last percentage divides by the risk of TWO. With CC in the denominator, Fig.~\ref{fig:transfer} reports a loss of 18.52\%. A ranking error in a larger menu can therefore account for an apparent advantage.

\paragraph{How far do the inputs extrapolate?}
We flagged a forecast when at least one retained feature exceeded its training range by more than $10^{-12}$ in either direction (Table~\ref{tab:features}). On graph A the fraction of bias forecasts flagged rose from 6.7\% to 82.4\% on changing the snapshot. The fraction of variance forecasts rose from 8.2\% to 86.2\%. Each forecast receives one flag even if several coordinates are outside their ranges. Reusing a forecast at several budgets adds no flags.
\begin{table}[tb]
\centering
\caption{Inputs outside the training range, by graph and device model. Denominators count bias forecasts by recipe and basis or variance forecasts by stream. The final column gives the Pearson correlation between forecast and evaluated signed $ZZ$ bias differences (DG minus CG) across 128 vectors.}\label{tab:features}
{\footnotesize\setlength{\tabcolsep}{6pt}
\begin{tabular}{@{}lrrr@{}}\toprule
Cell & Bias & Variance & $r$\\\midrule
KA & 137 / 2,048 & 209 / 2,560 & $0.749$\\
MA & 1,688 / 2,048 & 2,206 / 2,560 & $-0.880$\\
KB & 501 / 2,048 & 938 / 2,816 & $0.559$\\
MB & 1,937 / 2,048 & 2,374 / 2,816 & $0.688$\\\bottomrule
\end{tabular}}
\unskip
\end{table}

Clipping a predicted response to its training interval leaves the input unchanged. In MA, for example, only 212 of 2,048 predicted biases were clipped. The correlation of predicted and evaluated bias differences changed sign between KA and MA. Neither diagnostic identifies the cause of the ranking errors. In particular, the device and calibration date change together. S3 reports the clipping counts for all cells.

The circuit-dependent threshold also transferred unevenly. The common rule $j=2$ beat THR on MA by 0.000977 across the ten budgets. At ten seconds, outside this ten-budget contrast, the selector chose DG on 73 circuits although K1 preferred CG on all 128. On KB and MB the shortcut passed against $j=2$, but its descriptive gains over always using CG were only 0.000045 and 0.000013 (S7).

\begin{table*}[t]
\centering
\caption{Estimator sensitivity at one second on the 256 source circuits. Entries are mean RMSE for the normalised energy. Each row has 64 pairs. Refinement changes every occurrence of the specialised cut recipe in either basis. CG$^*$ uses refined $ZZ$ and direct grouped $X$. UU uses direct union-of-cones compilation for both groups. TWO retains its original actions and counts throughout, including at $\lambda=1$. Fixed refers to recipe identities alone. The gain is $100(O_{32}-O_{64})/O_{32}$, computed before rounding.}\label{tab:factor}
{\small\setlength{\tabcolsep}{5pt}\fit{\begin{tabular}{@{}lccrrrrrrr@{}}\toprule
Mask & $\lambda$ & Fixed & $F_{64}$ & TWO & $O_2$ & $O_{16}$ & $O_{32}$ & $O_{64}$ & Gain (\%)\\\midrule
Original & 0 & CG & 0.0207846 & 0.0199435 & 0.0199081 & 0.0220926 & 0.0217422 & 0.0199060 & 8.4453\\
Refined & 0 & CG$^{*}$ & 0.0180125 & 0.0188679 & 0.0180125 & 0.0220926 & 0.0194965 & 0.0180125 & 7.6117\\
Original & 1 & UU & 0.0027398 & 0.0076320 & 0.0033731 & 0.0025047 & 0.0025047 & 0.0025037 & 0.0387\\
Refined & 1 & UU & 0.0027398 & 0.0052681 & 0.0033710 & 0.0025047 & 0.0025047 & 0.0025025 & 0.0866\\
\bottomrule\end{tabular}
}}
\end{table*}

\subsection{Nominal time and billed resources}
A common price cap allows unequal scheduled times. Under a cap of 0.30 model resource units (RU), the price filter could substitute another candidate before independent validation. On 128 two-bridge circuits, TWO beat U32 by 0.001630 and 0.001631 under median and upper-decile overhead assumptions. With median overheads U32 selected eight seconds on 95 circuits and TWO on 40. These are modelled risk differences under a cap, with no measured savings in RU.

On the 128 two-layer, single-bridge circuits at one second, adding CC to TWO (THREE) reduced mean RMSE by 0.000890 relative to TWO and by only 0.000028 relative to fixed CC. Under the price cap for this same stratum, THREE and fixed CC selected identical recipes and counts for every circuit in both overhead scenarios (S6). The V3 price study excluded the four-layer circuits.

\subsection{Retrospective sensitivity to the estimator}
\label{sec:sensitivity}
For each reconstruction and correction setting we compare the best constant pair $F_{64}$ with a circuit-wise oracle $O_m$ using $m$ candidates. Table~\ref{tab:factor} uses each candidate's own archived integer counts. For $N$ circuits and a set $\mathcal P_m$ of pairs,
\[
 F_{64}=\min_{p\in\mathcal P_{64}}\frac1N\sum_i R_{ip},
 \qquad O_m=\frac1N\sum_i\min_{p\in\mathcal P_m}R_{ip}.
\]
Here $R_{ip}$ uses the estimator in that row of Table~\ref{tab:factor}. The 16 direct pairs are a subset of the 32 homogeneous pairs, themselves a subset of all 64. $O_2$ uses only DG and CG. The gap $O_{32}-O_{64}$ measures the opportunity from allowing mixed execution with full information. The gap $F_{64}-O_{64}$ measures the opportunity from adapting pair identity. Both use K1. They overlap and cannot be added as contributions to the gain over U32. For a rule with mean risk $R$, the realised improvement over a fixed pair is
\[
 F_{64}-R=(F_{64}-O_{64})-(R-O_{64}).
\]
The second term measures how much the rule leaves unrealised, including losses from restricting the candidate set.

\paragraph{A fixed mixed plan suffices at $\lambda=0$.}
For $ZZ$ on graph A, resolving the cross orientations leaves 80 of the original 112 histories. This reduces the variance of a joint attempt without reducing its two physical executions. Rescoring alone lowers the mean RMSE of CG from 0.020785 to 0.018284. Sampling on the refined support lowers it further to 0.018013. This is 9.68\% below the original TWO. The central estimate for CG$^*$ is below the continuous lower bound for the original DG on every source circuit, with minimum margin 0.001022. The regenerated moments have no independent physical error bound.

CG$^*$ matches $O_{64}$ on every source circuit. Keeping the 59 original switches to DG now increases risk each time. Thus the opportunity to improve on the best fixed identity is zero, yet the old decisions cost \val{NewOldLoss} RMSE (\val{NewOldCost}\% above CG$^*$). With archived counts at 0.25, 0.5 and 0.75~s, DG still beats CG$^*$ on 56, eight and two circuits, respectively. A usable selector would have to predict those reversals.

\paragraph{Could different counts reverse the result?}
We left CG$^*$ at its original one-second counts and allowed each of the other 63 pairs to allocate time continuously using its refined K1 moments. CG$^*$ still won on all \val{NewWin} circuits. Its advantage over the circuit-wise homogeneous oracle fell from \val{NewArchive}\% to \val{NewRelax}\%. A separate construction with circuit-specific integer counts suffices throughout the retrospectively chosen interval $[0.80,1.05]$~s under the perturbations in Supplement S9.3. This establishes the identity of the pair within this menu. Optimising its own counts can still help.

\paragraph{Does the identity transfer?}
At $\lambda=0$, changing only $ZZ$ in CG beat the original TWO on all 128 vectors in each transfer cell. With both bases refined across all 64 pairs at their archived one-second counts, CG$^*$ attained the minimum on \val{NewhitsKA} vectors in Kingston A and \val{NewhitsMA} in Marrakesh A. On graph B it did so on only \val{NewhitsKB} and \val{NewhitsMB}, respectively. Cutting both groups (CC$^*$) minimised mean risk on B in each device model and matched the oracle \val{NewmatchKB} times in each. The remaining exceptions rule out exact sufficiency there.

\paragraph{Correction favours direct execution.}
At $\lambda=1$ on the original branches, reselecting within TWO by predicted variance chooses DG throughout. Its risk is 0.003373, against 0.003289 for U32 and H64 after reselection and 0.002740 for fixed UU. The residual bias is the forecast error. With either mask on V3, UU is the best constant, $O_{16}=O_{32}$ on every circuit and only one circuit benefits from mixed pairs. Yet $O_{64}$ improves on UU on 234 circuits. After refinement, \val{NewShareDirect}\% of this mean gap is already available to an oracle choosing among direct recipes. Predictability remains open.

\subsection{Archived IBM Kingston measurements}
From 128 parent circuits the hardware study selected two families with strong forecasts in opposite directions and fixed nested 12-, 16- and 20-qubit extensions before execution. Each comparison matched the calibration within its pair. The two families at 12 qubits used different calibrations (Supplement S8).

\begin{figure}[ht]
\centering\resizebox{\linewidth}{!}{\begin{tikzpicture}[x=1cm,y=1cm,font=\rmfamily\large]
\fill[black!6] (0,.16) rectangle (14.48,1.85);\fill[orangeink!55] (6.154,.16) rectangle (6.2059999999999995,5.3);\draw[black!15] (2.28,.16)--(2.28,5.3);\node at (2.28,-.15) {-30};\draw[black!15] (3.5799999999999996,.16)--(3.5799999999999996,5.3);\node at (3.5799999999999996,-.15) {-20};\draw[black!15] (4.88,.16)--(4.88,5.3);\node at (4.88,-.15) {-10};\draw[black!65] (6.18,.16)--(6.18,5.3);\node at (6.18,-.15) {0};\draw[black!15] (7.4799999999999995,.16)--(7.4799999999999995,5.3);\node at (7.4799999999999995,-.15) {10};\draw[black!15] (8.78,.16)--(8.78,5.3);\node at (8.78,-.15) {20};\draw[black!15] (10.08,.16)--(10.08,5.3);\node at (10.08,-.15) {30};\draw[black!15] (11.379999999999999,.16)--(11.379999999999999,5.3);\node at (11.379999999999999,-.15) {40};\draw[black!15] (12.68,.16)--(12.68,5.3);\node at (12.68,-.15) {50};\draw[black!15] (13.98,.16)--(13.98,5.3);\node at (13.98,-.15) {60};\node[anchor=west] at (.02,4.88) {12/039\ \ CG};\draw[teal,line width=1.05pt] (5.015762114828915,4.88)--(7.7373926303227085,4.88);\draw[teal] (5.015762114828915,4.79)--++(0,.18);\draw[teal] (7.7373926303227085,4.79)--++(0,.18);\fill[teal] (6.38298903698549,4.88) circle (.096);\node[anchor=west] at (.02,4.023) {12/079\ \ DG};\draw[teal,line width=1.05pt] (3.683235966816978,4.023)--(13.180081989627748,4.023);\draw[teal] (3.683235966816978,3.933)--++(0,.18);\draw[teal] (13.180081989627748,3.933)--++(0,.18);\fill[teal] (6.846522946715034,4.023) circle (.096);\node[anchor=west] at (.02,3.166) {16/039\ \ CG};\draw[teal,line width=1.05pt] (5.17903553316186,3.166)--(7.551420220177207,3.166);\draw[teal] (5.17903553316186,3.076)--++(0,.18);\draw[teal] (7.551420220177207,3.076)--++(0,.18);\fill[teal] (6.368920878533409,3.166) circle (.096);\node[anchor=west] at (.02,2.309) {16/079\ \ DG};\draw[teal,line width=1.05pt] (2.611133278581196,2.309)--(13.389467866558384,2.309);\draw[teal] (2.611133278581196,2.2190000000000003)--++(0,.18);\draw[teal] (13.389467866558384,2.2190000000000003)--++(0,.18);\fill[teal] (7.109147604750503,2.309) circle (.096);\node[anchor=west] at (.02,1.452) {20/039\ \ CG};\draw[redink,line width=1.05pt] (4.572863782318684,1.452)--(6.670561100989868,1.452);\draw[redink] (4.572863782318684,1.3619999999999999)--++(0,.18);\draw[redink] (6.670561100989868,1.3619999999999999)--++(0,.18);\draw[draw=redink,fill=white,line width=1.25pt] (5.538944541583167,1.3619999999999999) rectangle ++(.18,.18);\node[anchor=west] at (.02,0.5949999999999998) {20/079\ \ CG};\draw[redink,line width=1.05pt] (2.671222527628235,0.5949999999999998)--(10.058576141063718,0.5949999999999998);\draw[redink] (2.671222527628235,0.5049999999999998)--++(0,.18);\draw[redink] (10.058576141063718,0.5049999999999998)--++(0,.18);\draw[draw=redink,fill=white,line width=1.25pt] (8.13539822308266,0.5049999999999998) rectangle ++(.18,.18);\node[anchor=west,font=\rmfamily\bfseries\large] at (0,5.58) {Case};\node at (4.15,5.57) {Other closer};\node at (10.12,5.57) {Selected plan closer};\node at (8.1,-.65) {$10^3 d$ (absolute error difference)};\end{tikzpicture}
}
\caption{Kingston. Positive $d$ means the selected plan had smaller absolute error. Bars are conditional 95\% percentile intervals from 10,000 resamples of complete logical attempts. The narrow shaded band marks $|d|\le0.0002$. Open squares on grey denote the timing-invalid 20-qubit comparisons. Widths share ancestry.}\label{fig:hardware}
\end{figure}
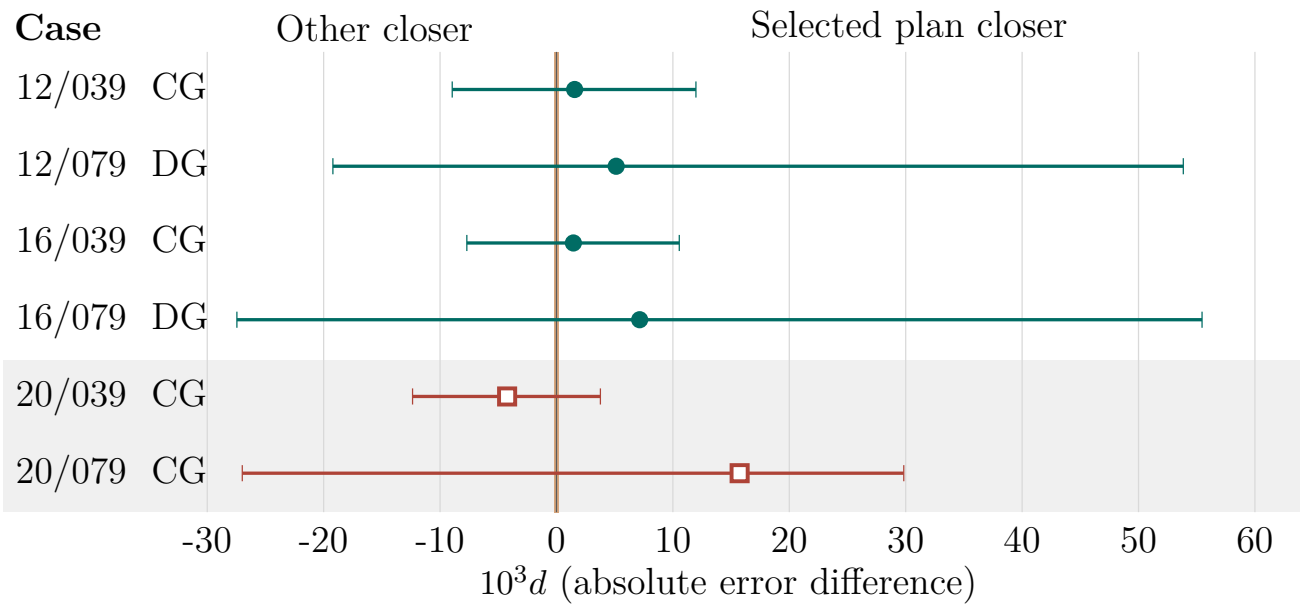

For each pair let $e_p$ denote the signed error of the measured $\Local$ relative to K0 and $d=|e_{\rm alternative}|-|e_{\rm selected}|$. The forecast matched the observed ordering in both families at 12 and 16 qubits. The predictions stayed CG for family 039 and DG for 079 across those widths. One of these four selections had the smaller absolute $ZZ$ error and three had the smaller absolute $X$ error. At 16 qubits the signed $X$ differences reversed both $ZZ$ orderings. The two arms used separate measurement records and different allocations. These realisations do not isolate a cause.

At 20 qubits the server schedule contained an extra 8~ns wait in each family's grouped $X$ program shared by both arms. The strict timing criterion failed. Descriptively, both predictions were CG and one agreed with the observed winner. This width provides no switching contrast. The wait does not identify the reason for the reversal.

All six intervals in Fig.~\ref{fig:hardware} span zero. Even the four technically usable comparisons concern just two selected lineages. The entire historical campaign had 2.286370 RU confirmed and 0.039930 RU pending at closure. Across the first two widths the selected arms cost 0.598720 RU versus 0.366508 RU for always DG (63.36\% more). Only family 039 contributed to the reduction in mean absolute error over DG. There was no equal-RU U32 comparison.

\paragraph{Reprocessing the same attempts.}
Across the four eligible comparisons, mean absolute error (MAE) was 0.025119 for DG and 0.024365 for the original TWO choices. Subtracting the forecasts gave 0.007293 and 0.007752. The conditional 95\% intervals for DG minus TWO were $[-0.002721,0.004272]$ and $[-0.003933,0.002911]$, respectively. Reselection after full forecast subtraction chose DG in every case. Without correction, rescoring the recorded CG branches improved three absolute errors but increased the fourth enough to raise CG MAE from 0.027433 to 0.029119. These are reanalyses of the same bits. The device never sampled the refined distribution.

\section{Discussion}
In the original one-second comparison, the simulated benefit of switching on the source panel survives even if the best fixed identity can divide time continuously. At $\lambda=0$, refinement removes the benefit of switching while preserving the value of mixing modes. Replaying old TWO decisions then incurs a loss. Reselecting at $\lambda=1$ is a separate variance-based decision. Here a fixed identity still permits circuit-specific compilation, branch weights and counts. Refinement affects only the cut recipe with specialised initial bridge preparation.

\subsection{Practical deployment implications}
Consider a cloud runtime handling a batch of shallow Ising circuits with new edge weights at each optimisation step. The client requests one normalised expectation per circuit. Before dispatch, a planning service groups the terms by basis, obtains a device snapshot and compiles the feasible $ZZ$ alternatives together with the shared $X$ streams. It can cache a routing template across parameter updates if the layout and gate structure remain valid. It must still recompute angle-dependent branch weights and check durations, active links and measurement support. A change of target or calibration requires revalidation.

\paragraph{A decision on the critical path.}
For a one-second request with the descriptors in the worked example, the service would assign 1,564 paired attempts to cut $ZZ$ and 718 direct attempts to $X$. This is 3,846 physical shots. The direct choice would assign 1,535 attempts to $ZZ$ and 2,298 to $X$, or 3,833 physical shots. Similar totals conceal different requirements for mid-circuit operations and for pairing records. The service must preserve the branch and trial identifiers across fragments, check that each pair is complete and combine signed scores before returning the scalar. A missing fragment prevents reconstruction of that attempt. Retrying it can consume additional time and change the calibration associated with the pair.

\paragraph{Which budget is binding?}
A service with a charge limit must also price the packaged jobs. A latency deadline additionally depends on compilation, queueing, network transfers and classical reconstruction. Summed device time cannot certify that deadline. A change in packaging can force a shorter nominal schedule even when the client buys the same resource allowance. The hardware comparison illustrates the distinction. Over the first two widths the observed reductions in mean absolute error relative to DG were 3.75\% and 2.47\%, at 63.36\% higher combined charge. These observations cannot support a promise of lower cost or shorter turnaround.

\paragraph{When to keep the simpler policy.}
If a validated fixed recipe already matches the selector at the requested horizon, the service can avoid compiling the second candidate and still adapt the counts. THR saves one allocation call when both candidates are feasible, while retaining the need for both sets of descriptors. We did not measure end-to-end latency savings. Frequent extrapolation, an unavailable intermediate measurement or a changed timing envelope should trigger a check of the validated alternatives before dispatch. A production policy would need an explicit fallback or would decline the request if no validated plan fits. These are proposed safeguards. The present experiments did not test a live cloud scheduler.

\subsection{Threats to validity}
The intrablock energy excludes bridge terms. The circuits are shallow and the candidate pairs were selected after historical inspection. We regenerated both moments of the specialised cut streams in both bases on V3 and V4. Other noisy moments remain archival inputs. The V3 allocation bounds assume additive device time, independent attempts and fixed K1 moments. The smallest separation is numerically positive but small. The perturbation test provides no calibration guarantee. V4 uses assigned counts and shared vectors. The change on graph B cannot isolate a causal effect of topology. Drift, idle noise, cross-talk and correlations between jobs can change both terms of Eq.~\eqref{eq:risk}. Hardware case selection, timing validity and calibration differences further constrain inference.

\subsection{What would establish a deployment gain?}
An independent study should predefine direct and cut candidates, both masks, equal access to correction and the accuracy metric. It should estimate variance for the revised scores, reallocate attempts and quantify out-of-training bias prediction errors before testing new circuits. Short budgets and a one-second control would separate a change in the crossover from its disappearance. A hardware comparison would need matched charges at several calibrations.

\paragraph{Circuit depth and the value of adaptation.}
Does circuit-dependent selection regain value after estimator refinement as circuits become deeper? Direct execution may accumulate more hardware error, while repeated cuts can raise reconstruction variance. The balance could favour different recipes on different circuits. A depth study should hold width and topology fixed and distinguish fixed evolution time $d\Delta$ from fixed step duration $\Delta$ over $d$ layers. Predictions should then be tested on physical processors under matched resource budgets.

\paragraph{Budget-aware reconstruction.}
Selection could also operate within reconstruction. Beyond the ideal zeros used here, omitting small nonzero contributions deliberately changes the estimator. At a fixed budget, let $b$ be its initial signed bias and $\delta$ the change due to omission. Mean squared error falls exactly when the variance saved exceeds $2b\delta+\delta^2$. A pre-execution estimate of this trade-off could guide branch selection, shot allocation and the subsequent choice between direct and cut execution.

\section{Conclusion}
A runtime can gain from using different execution methods for different parts of one observable. How often it should change those methods between circuits is a separate question. On the 256 source circuits at one nominal second, the two-pair selector reduced mean RMSE by \val{Source}\% relative to the implemented uniform-mode selector U32. The best single pair among all 64, chosen in hindsight, already mixed cut $ZZ$ with direct grouped $X$. Against that stronger control the reduction was \val{Fixed}\%. This second comparison isolates the gain from switching under the original estimator without bias subtraction.

The distinction changes the scheduling decision. When we retrospectively evaluated the refined sampling distribution using recomputed model moments, the same mixed pair sufficed on every source circuit at one second. Its original integer counts beat the continuous lower bound for each of the other 63 pairs. A runtime could then keep the recipe pair fixed and tailor measurement counts to each circuit. A feasible plan that beats these bounds on every circuit rules out any benefit from switching within the menu. The test requires no exact solution of the competing integer allocation problems.

This conclusion depends on the estimator, the time budget and the graph--device combination. With full forecast subtraction, most of the remaining opportunity lay among direct recipes. On transfer, the refined mixed pair attained every minimum in only one of four settings at archived counts. A deployment study should therefore compare against a locally validated fixed plan using the same estimator and the same resource constraint. The selected Kingston comparisons leave the gain at equal billed cost unresolved.

\paragraph{Data and code.}
Email either author at the address on the title page to request the analytical package and archive access conditions.
\clearpage
\begingroup\small\raggedright\interlinepenalty=10000
\makeatletter
\let\originalbibitem\@bibitem
\def\@bibitem#1{\def\entrykey{#1}\def\splitkey{nguyen2026}\ifx\entrykey\splitkey\if@firstcolumn\ifdim\pagetotal>110pt\newpage\fi\fi\fi\originalbibitem{#1}}
\makeatother
\let\startrefs\thebibliography
\renewcommand{\thebibliography}[1]{\startrefs{#1}\setlength{\baselineskip}{10.25pt}\setlength{\itemsep}{1.7pt}\setlength{\parsep}{0pt}}
\phantomsection\pdfbookmark[1]{References}{refsection}

\par\endgroup
\clearpage
\captionsetup{hypcap=false}
\setcounter{section}{0}
\setcounter{table}{0}
\setcounter{figure}{0}
\setcounter{equation}{0}
\renewcommand{\thesection}{S\arabic{section}}
\renewcommand{\thetable}{S\arabic{table}}
\renewcommand{\thefigure}{S\arabic{figure}}
\renewcommand{\theequation}{S\arabic{equation}}
\renewcommand{\theHsection}{supp.\arabic{section}}
\renewcommand{\theHtable}{supp.\arabic{table}}
\renewcommand{\theHfigure}{supp.\arabic{figure}}
\renewcommand{\theHequation}{supp.\arabic{equation}}

\twocolumn[{
\begin{center}
{\large\scshape Supplementary Information\par}\vspace{6pt}
{\fontsize{16}{19}\selectfont\bfseries\maintitle\par}
\vskip 4pt{\large\subtitletext\par}
\authorblock
\end{center}\vspace{4pt}
}]
\section{Circuits and sampling units}
\label{sec:model-panels}

An offline circuit and its query form a \emph{root}. The first Ising ladder has rails $(0,1,2)$ and $(3,4,5)$ and rungs $(i,i+3)$ for $i=0,1,2$. Add six to each index for the second ladder. Single bridges connect $(2,6)$ or $(5,9)$. Graph A uses both. Graph B moves the second to $(3,11)$ with its weight unchanged. Degrees are preserved as a multiset, but four-cycles fall from five to four.

The four studies V1--V4 draw $J_e\in[0.500,1.250]$, $h_i\in[0.400,1.200]$ and a common layer step $\Delta\in[0.105,0.290]$ on inclusive grids spaced by 0.001. We hash the study salt, instance or pair key and field tag separated by slashes with SHA-256. The integer from the first 16 hexadecimal digits modulo grid size gives a zero-based index. V1--V3 order weights by sorted edge and choose single bridges by draw parity. V4 indexes bridges by role and internal edges by sorted order, matching A to B.

Columns give layers and bridge multiplicity. Development cases are separate, two per stratum in V1--V3.
\begin{center}
\footnotesize\setlength{\tabcolsep}{3pt}
\begin{tabular}{@{}lrrrr@{}}
\toprule
Panel & Development & 2-double & 2-single & 4-single \\
\midrule
Shared training bank & -- & 24 & 24 & 48 \\
V1, initial menu & 6 & 128 & 32 & 32 \\
V2, enlarged menus & 6 & 256 & 64 & 64 \\
V3, budget study & 6 & 256 & 128 & 128 \\
V4, paired transfer & 3 pairs & 128 pairs & -- & -- \\
\bottomrule
\end{tabular}
\end{center}
Training, development and fresh test panels had no duplicate signatures by family, blocks, labelled weighted edges, ordered fields and depth. This check permits equivalence under relabelling. Two earlier Kingston cases recur in a historical prediction panel. Menu search reused V1 and a later bound reused V2. Price subsets reuse nominal circuits. Each V4 vector contributes one unit across both graphs, both devices, budgets and packing repeats. S8 covers hardware selection.

\section{Physical recipes and reconstruction}
\label{sec:model-recipes}

\paragraph{Target.}
For all edges $E$, the 14 internal edges $I$, $Z_{ab}=Z_aZ_b$ and $W=\sum_{e\in I}|J_e|+\sum_i|h_i|$, the noiseless reference (K0) uses
\[
 |\psi\rangle =
 \left(e^{i\Delta\sum_i h_i X_i}e^{i\Delta\sum_{e\in E}J_e Z_e}\right)^d
 |+\rangle^{\otimes 12},\]\[
 \Local=\frac12-
 \frac{\sum_{e\in I}J_e\langle Z_e\rangle+
       \sum_i h_i\langle X_i\rangle}{2W}.
\]
The normalised intrablock energy $\Local$ excludes bridge terms, although they enter the evolution. Here $d$ counts layers. Streams measure subsets of the 14 $ZZ$ and 12 $X$ terms with the signed weights $w_a$ above. Add the offset once.

\paragraph{Compilation.}
We rank connected placements by distance, controlled-$Z$ (CZ) errors and readout errors, using the larger duration and error across link directions. Shortest-path routing looks ahead eight instructions and prioritises wire availability or link error. A swap uses three controlled-$X$ gates, each a CZ between target Hadamards. Two controlled-$X$ gates around a virtual $R_Z$ implement $R_{ZZ}$.

Whole-circuit recipes try four placements, both edge orders and both routing priorities. D0 minimises duration. D1 minimises the error proxy over layouts distinct from D0's, ranking both bases jointly. Cutting uses only the first placement per block and one routing priority, confounding the effect of cutting with layout search.

Local recipes trace Pauli support backwards and try two placements per cone with both orders and routes. L-union pools terms by basis for speed. L-grouped favours low error and greedily groups cones by Jaccard overlap, starting a group when the best overlap is below 0.6 and fewer than four groups exist in that basis.

\paragraph{Cut branches.}
For $\theta=-2J_e\Delta$, $c=\cos(\theta/2)$ and $s=\sin(\theta/2)$, the quasiprobability decomposition assigns $c^2$ to paired identities, $s^2$ to paired $Z$ conjugations and $2cs$ each to $(F,M)$ and $(M,F)$. The operation $F$ applies $R_Z(\xi\pi/2)$ with uniform sign $\xi$ and scores $\xi$. The measurement $M$ scores $(-1)^m$ for reported $Z$ bit $m$. Ideally their signed maps are $-i[Z,\rho]/2$ and $(Z\rho+\rho Z)/2$, giving the cross term $-ics[Z\otimes Z,\rho]$.

For disjoint first-layer bridges we can apply these rotations before internal gates. Specialised preparation then uses the positive $X$ eigenstate on both sides for the identity branch and the negative one for paired $Z$ conjugations. Cross branches prepare independently signed $Z,Y$ or $Y,Z$ eigenstates and multiply both signs into the score.

\paragraph{Eligibility.}
Of four cut recipes, one keeps every history and one matches the parity of cross branches on each block to its terminal $Z$ parity (zero for $X$). The remaining two use a common term mask, one with the specialised preparation and one with ordinary gates.

On each block propagate the restricted terminal Pauli backwards through ordinary slots, ignoring phases. For a rotation about $P$, keep $Q$ and also $PQ$ if $P,Q$ anticommute and the angle has nonzero sine. At bridge wire $u$, keep $Q$ for a diagonal branch (bit 0) or $Z_uQ$ for either cross orientation (bit 1). Read bits in forward order, most significant first. Both blocks must admit a string of $I$ and $X$ at the initial plus state for the same history. This conservative ideal test can retain zeros. Noise can break ideal cancellations. S7 gives the masks and S9 examines orientation.

\paragraph{Joint score.}
For history $b$ let $a_b$ be the product of branch coefficients and $m_{ab}$ indicate term eligibility. Sample one history for both fragments from the union over terms with probability $|a_b|/\Gamma$, where $\Gamma$ sums absolute weights on that union. For slot sign product $\sigma$ and terminal eigenvalue product $y_a$,
\[
 Y=\Gamma\,\operatorname{sgn}(a_b)\,\sigma\sum_a w_a m_{ab} y_a .
\]
Direct scores sum $w_a y_a$. Second moments retain all within-stream cross products using symmetric differences of terminal supports.

\paragraph{Device model (K1).}
Kingston (K, 15 April 2026) and Marrakesh (M, 26 February 2025) differ in device and calibration date. A gate of dimension $q$ and reported error $e$ has local depolarising replacement probability $qe/(q-1)$. Virtual $Z$ and reset to $|0\rangle$ are ideal. Reset takes time. There is no idle noise. Terminal and intermediate readout map a signed mean $z$ to $(1-p_{10}-p_{01})z+p_{01}-p_{10}$ for $p_{ij}=P(i|j)$. Kingston specifies intermediate duration. Marrakesh uses ordinary readout duration by assumption.

Operations start when wires become available. Final readout is aligned. Even unused slots reserve full time. Preparation reserves the longer of $X$ and $\sqrt X$. Signed $X,Y$ preparations have attenuation $1-2e_{\sqrt X}$ and signed $Z$ has $1-e_X$, since only one outcome uses $X$. Attempt time $t_j$ sums execution durations rounded up to nanoseconds plus $250\,\mu\mathrm{s}$ per execution, one for direct and two for cut. Planning, queueing and job overhead are excluded.

\section{Forecasts, allocation and bounds}
\label{sec:model-policies}

\paragraph{Frozen forecasts.}
V1 fitted 32 ridge models on 96 circuits, two per recipe and basis. Logical features encode stratum, depth, bridge count and occurrences, first and total step size, means and root-mean-squares of couplings and fields, absolute bridge weight, term count and weight fractions for bridges and fields. Only compilation distinguishes matched graphs. Inputs exclude test moments and device labels. Each group adds stream count and means and maxima of duration, score bound $M_j$, second-moment proxy $P_j$, error proxy, CZ count and term count. Variance uses individual stream values too. The error proxy sums replacement probabilities plus terminal assignment errors for direct streams.

Direct streams use $M_j=\sum_a|w_a|$, $P_j=\sum_a w_a^2$. Cut streams use
\[
 M_j=\Gamma\max_b\sum_a|w_a|m_{ab},\]\[
 P_j=\Gamma\sum_b |a_b|\sum_a w_a^2 m_{ab}.
\]
For $p_j=\max(P_j,M_j^2/64,10^{-15})$, targets are signed group bias and $\log(\max(v_j,10^{-15})/p_j)$ from training midpoints. Each root has weight one, split equally across streams for variance. Drop columns of range at most $10^{-12}\max(1,\max|x|)$. Use weighted population standardisation and weighted squared error plus $\|\beta\|_2^2$ excluding the intercept. Clip both predictions to their training target ranges. Exponentiate the second and multiply by $p_j$ to recover predicted variance. Stored normal equations had absolute residuals below $2.3\times10^{-13}$.

\paragraph{Controls.}
Pair letters specify $ZZ,X$ in order, with D for D1, U for L-union, G for L-grouped and C for the masked cut with specialised preparation. The uniform-mode menu (U32) has $4^2+4^2$ pairs. The hybrid menu (H64) has all $8^2$, including physical duplicates. The two-pair selector (TWO) compares DG and CG. The three-pair selector (THREE) adds CC. Policies share allocations for shared pairs.

Write $b_g$ for signed group bias, $v_j$ for per-attempt variance and $n_j$ for attempts in stream $j$. For independent attempts and streams the root mean squared error (RMSE) satisfies
\[
 R^2=(b_{ZZ}+b_X)^2+\sum_j v_j/n_j,\]\[
 1\le n_j\le100{,}000,\quad n_j\in\mathbb Z,\quad
 \sum_j n_jt_j\le T .
\]
TWO allocates using forecasts for each feasible pair and takes the first within $10^{-12}$ of minimum predicted RMSE. Evaluation holds counts fixed, using K1 variance and the difference between K1 and K0 means for bias. V3 and V4 use interval midpoints for central risks. Identical actions and counts give zero paired difference.

\paragraph{Allocation.}
For two streams enumerate one count and fill the other for positive variance. With more streams, adding a nonpositive penalty gives a variance lower bound for any $\lambda\ge0$,
\[
 \sum_j\min_{1\le n\le100{,}000,\,n\in\mathbb Z}
   (\widehat v_j/n+\lambda t_j n)-\lambda T .
\]
After 56 bisections the solver fills slack by marginal variance gain per time and tries up to three pairwise optimisation sweeps. The gap compares feasible RMSE with the dual lower bound converted to RMSE at the same forecast bias. The $10^{-6}$ target is heuristic. One V3 example reached $1.57\times10^{-5}$.

The threshold rule (THR) discards pairs with $\sum_jt_j>T$ and minimises $\sqrt{B_p+A_p/T}$ before allocating once, favouring DG within $10^{-12}$. Here $A_p=(\sum_j\sqrt{\widehat v_j t_j})^2$ and $B_p=(\widehat b_{ZZ,p}+\widehat b_{X,p})^2$. Both rules report infeasibility for an empty set. A crossing $T^*=(A_{CG}-A_{DG})/(B_{DG}-B_{CG})$ gives a DG to CG switch for positive differences and the reverse for negative differences, subject to feasibility. Opposite signs or one zero give dominance. Two zeros give equality throughout.

\paragraph{One second on V3 circuit 000.}
D1 and C measure $ZZ$ and the four G streams measure $X$. The last two columns count attempts.
\tablein{{\footnotesize\setlength{\tabcolsep}{5pt}\begin{tabular}{@{}lrrrr@{}}\toprule Stream & $t_j$ (ns) & $\widehat v_j$ & DG & CG\\\midrule D1 & 262584 & 0.0062982170 & 1535 & --- \\
C & 520148 & 0.1327552828 & --- & 1564 \\
$G_2$ & 262212 & 0.0022081578 & 910 & 285 \\
$G_3$ & 256436 & 0.0001771046 & 261 & 81 \\
$G_4$ & 259272 & 0.0014330892 & 737 & 230 \\
$G_5$ & 256572 & 0.0003972408 & 390 & 122\\\bottomrule\end{tabular}}
}
The predicted $ZZ$ biases are 0.0194146142 for D1 and 0.0127233853 for C. The grouped $X$ bias is 0.0049534186. DG takes 999,755,700~ns and 3,833 shots. CG takes 999,947,552~ns and $2(1{,}564)+718=3{,}846$ shots. Predicted RMSEs are 0.02457585 and 0.02041501. Both rules select CG using the unrounded forecasts.

\paragraph{Numerical bounds.}
Direct K0 means have a separate $2\times10^{-12}$ guard. Cut means and variances use radius $5\times10^{-12}(1+M_j^2)$ under both models. For direct K1 the first two raw moments use the omitted norm plus $2\times10^{-10}$ as radius. In dense propagation on $q$ qubits the omitted norm equals the coefficient one-norm of the score polynomial times $2\times10^{-10}+2^qD$. Here $D$ sums, over channel fusions, the largest absolute row mass discarded at threshold $10^{-15}$. Intersect moment intervals with $[-M_j,M_j]$ and $[0,M_j^2]$, respectively. For variance subtract the squared mean interval from the second moment and intersect with $[0,M_j^2]$.

These guards address numerical precision only. Ordinary scoring uses guarded K0, the V3 bound literal K0, and V4 the hull. Taking the hull of both K0 records on V3 changed the one-second mean margin by less than $2\times10^{-11}$, preserving 193 strict wins.

For total bias interval $[l,h]$ and variance endpoints $v_j^\pm$, Cauchy--Schwarz gives a lower bound allowing unrestricted continuous allocation. Feasible counts give an upper bound. Round outwards for circuit $i$ and pair $p$,
\[
\begin{aligned}
 \ell_{ip}^2 &=\max(0,l,-h)^2+
    \frac{(\sum_j\sqrt{v_j^- t_j})^2}{T},\\
 u_{ip}^2 &=\max(|l|,|h|)^2+\sum_j v_j^+/n_j .
\end{aligned}
\]
For selected pairs $s_i$ take $U=N^{-1}\sum_i u_{i,s_i}$. The homogeneous bound $L_{32}$ averages the per-circuit minimum of $\ell_{ip}$ in U32. The retrospective fixed bound $\fixbound$ minimises the panel mean of $\ell_{ip}$ over H64. Both allow circuit-specific counts. A positive $L-U$ rules out reallocation alone in that class. A negative gap cannot rank feasible plans. Relative margins use $1-U/L$ for $L>0$. These bounds concern the stated recipes and model moments only.

\paragraph{Extrapolation.}
Cells combine device (K or M) and graph (A or B). \emph{Outside} counts forecasts with any input beyond its training range by more than $10^{-12}$. \emph{Clipped} counts forecasts whose output was clipped. B and V count bias and variance forecasts once across budgets for 128 vectors per cell. Gap is the maximum feasible minus lower forecast RMSE scaled by $10^6$.
\tablein{{\footnotesize\setlength{\tabcolsep}{2.4pt}\begin{tabular}{lrrrrrrr}\toprule Cell & B & Outside & Clipped & V & Outside & Clipped & Gap\\ \midrule
KA & 2048 & 137 & 7 & 2560 & 209 & 77 & 22.24\\
MA & 2048 & 1688 & 212 & 2560 & 2206 & 154 & 51.49\\
KB & 2048 & 501 & 46 & 2816 & 938 & 200 & 27.83\\
MB & 2048 & 1937 & 406 & 2816 & 2374 & 370 & 58.02\\\bottomrule\end{tabular}}
}
Two V3 selections from H64 had a rival within the allocation gap. Thus comparisons concern the implemented ranking. Each V4 cell has 98,304 candidate-budget records. Frequent input extrapolation in MA coexists with a changed calibration snapshot, precluding causal attribution.

\section{Decisions, uncertainty and stopping rules}
V1 motivated the pair restriction tested on new circuits in V2. V3 studied time thresholds (3A), price feasibility (3B) and adding CC (3C). V4 tested transfer. Historical reanalyses, ablations, choice pathways and rankings of fixed pairs are descriptive.

\paragraph{Paired inference.}
The unit is a circuit in V1--V3 and one vector shared across four cells in V4. Price panels are subsets. Numerical uncertainty gives $[R_a^--R_b^+,R_a^+-R_b^-]$ for $a-b$, exactly zero for identical streams and counts. Positive gain favours $b$. To quantify sampling uncertainty we resampled whole units with replacement 50,000 times at the original size, using PCG64 integer indices in manifest order and sharing draws within families. Linearly interpolated percentiles of the corresponding resampled mean endpoints give separate one-sided bounds without simultaneous two-sided coverage guarantees.
\begin{center}\footnotesize\setlength{\tabcolsep}{3pt}
\begin{tabular}{@{}llr@{}}\toprule
Study & Seeds, in panel order & Tail probability\\\midrule
V1 & 831765 & .025, $.025/12$, .05\\
V2 & 910221 nominal, 910222 cost & .005 and .0025\\
V3 & 310001--3 nominal, 310004--5 cost & .001\\
V4 & 412201 nominal, 412202 cost & .001\\\bottomrule
\end{tabular}
\end{center}
V1 orders tests by menu, policy and shots. V3 orders strata by (layers, bridges) as $(2,2),(2,1),(4,1)$, with prices for the first two. Benefit tails sum to .039 in V3 and .036 in V4, separately.

\paragraph{Decisions.}
For gain $(m,l)$ the lower numerical mean must reach $m$ and the lower bootstrap bound exceed $l$. An upper bound below $m$ or at most $l$ fails. Noninferiority requires an upper bound below 0.0002 on excess risk and fails if the lower bound reaches 0.0002. Remaining cases are inconclusive. Joint tests require every component and full coverage to pass, and fail if any component fails. Decisions precede rounding.

\section{From the pilot to independent controls}
\paragraph{Motivation.}
An earlier Kingston pilot measured each of two circuits twice. Retrospectively combining cut $ZZ$ with direct D1 for $X$ (CD) reduced absolute error relative to both uniform estimates in all four records. Across those records the root mean square errors were 0.020509 for CD, 0.025621 for direct, 0.030840 for cut and 0.036198 for the reverse mix. Reusing measurements supplies no additional independent circuits. The pilot remained inconclusive and gave no prospective test of CG, which uses grouped cones for $X$. The 35 jobs, 30,648 shots and 1.493985 resource units (RU) are separate from S8.

\paragraph{V1.}
Adding CD and its reverse to the eight identical-recipe pairs (U8) gave the ten-pair hybrid menu (H10). The oracle gain of 0.000792 (lower bound 0.000610) passed $(0.0005,0.0002)$, with at least 51 of 128 circuits reaching 0.0005 against a requirement of 20. The H10 policy reduced mean risk from 0.023710 to 0.022854 versus U8 and passed the 0.0002 gain criterion. Lower bounds were positive against U8, ten constants and a choice based on training data. Changing counts alone gained 0.000064, below the required 0.0001. Prices lacked independent validation, limiting their interpretation to a sensitivity check.

Reusing V1 to compare H64 with U32 gave 8.6312\% and suggested DG and CG. A separate integer heuristic gave different counts for 145 of 8,192 candidates without changing the selected identities. Scoring the original counts recovered the archived risks.

\paragraph{V2.}
The one-second test used 256 new circuits. Relative to U32 the mean gains of H64 and TWO were 0.001653 and 0.001655. Both met $(0.0005,0.0002)$. TWO minus H64 was $-0.00000177$ (upper bound 0.00000890), meeting noninferiority. Gains over CG and DG were 0.000638 and 0.001999, passing $(0.0002,0)$. A retrospective 7.3803\% comparison reused these circuits with a different denominator, the continuous homogeneous bound. TWO underperformed H64 in the two-layer single-bridge stratum, motivating 3C.

Price gains required $(0.0002,0)$ at median overhead and $(0,0)$ at the 90th percentile (p90). Screening and independent validation used 32 and 256 packaging draws (seeds 910223--4). Both arms required validation $q_{.9}\le0.30$ RU. At median overhead U32 covered 127 of 128 circuits and the others all 128. At p90 each policy except DG missed one circuit. These omissions did not always coincide, so the effective paired counts differed. Switching passed only at median overhead. Requiring both scenarios left all three price comparisons inconclusive, even under alternative packing. This motivated the separate feasibility filter in 3B.

\section{Budget dependence and menu restrictions}
All 39 V3 tests passed. Gains over the relaxed homogeneous bound and the nominal gain from adding CC on single bridges required $(0.0005,0.0002)$.

\paragraph{Time thresholds (3A).}
The grid in seconds was 0.25, 0.5, 0.75, 1, 1.25, 1.5, 2, 3, 4, 6, 8 and 10. Excluding 1 and 10, rule $j$ takes DG on the first $j$ budgets and CG thereafter with circuit-specific allocations. We averaged the ten risks within circuit. THR passed $(0.0002,0)$ against all eleven rules with its smallest gain at $j=2$, and met noninferiority to TWO and the better K1 action.

Across all twelve budgets, 79 circuits never switched under K1 and 177 switched once, with 100 transitions correctly located. THR matched TWO, but none of the 30,720 continuous stream counts (5.71--19,202.65) reached a limit. At $0.95T^*$ and $1.05T^*$, rounded to nanoseconds half up and retaining only complete in-range pairs, THR regret exceeded $10^{-12}$ in \val{LocalBad} of 356 records. At 4, 6, 8 and 10~s the grid choices and counts matched fixed CG exactly.

\paragraph{Retrospective ablations.}
The separate score replaces the squared sum of predicted biases with $\widehat b_Z^2+\widehat b_X^2$ in integer scoring. The $ZZ$-only control (ZZonly) omits $X$ from both parts of the continuous selection score. Each choice retains its original joint allocation for full-target evaluation. Wins, losses and mean gains compare joint scoring with each control. The rows overlap because the twelve-budget grid contains both other panels.
\tablein{{\footnotesize\setlength{\tabcolsep}{3.1pt}\begin{tabular}{llrrrrr}\toprule Horizon & Control & Rows & Changes & Wins & Losses & Gain\\ \midrule
1 s & separate & 256 & 28 & 25 & 3 & 0.0001450\\
1 s & ZZonly & 256 & 6 & 4 & 2 & 0.0000141\\
10 budgets & separate & 2560 & 186 & 166 & 20 & 0.0000857\\
10 budgets & ZZonly & 2560 & 51 & 47 & 4 & 0.0000209\\
12 budgets & separate & 3072 & 214 & 191 & 23 & 0.0000835\\
12 budgets & ZZonly & 3072 & 57 & 51 & 6 & 0.0000186\\\bottomrule\end{tabular}}
}
At one second both group biases were positive in forecasts and K1 for all 512 action-circuit pairs, ruling out cancellation. The small penalty for dropping $X$ from the decision limits the evidence that full scoring is necessary.

\paragraph{Adding CC (3C).}
In the two-layer single-bridge stratum at one second THREE gained 0.000890 over TWO but only 0.000028 over CC, falling to zero against CC at ten seconds. THREE protected against loss to TWO on double bridges. Descriptively, on 128 four-layer circuits with a single bridge at one second the gains over TWO and CC were 0.000119 and 0.004487.

\paragraph{Model prices (3B).}
Static and dynamic programs pack separately, retaining common cut histories. Jobs allow 250 primitive unified blocs (PUBs) and 25,000 physical executions each. Scheduled time plus class-specific overhead per job divided by 60~s gives model RU. Historical Kingston charges less scheduled time, floored at zero, gave medians of 2.391817 and 2.396844~s and p90 values of 2.551868 and 2.442457~s for 21 static and 12 dynamic jobs. Both devices use this sensitivity model.

We screened 64 pairs at 0.25, 0.5, 1, 2, 4, 8, 12 and 16~s on 32 draws, requiring $q_{.9}\le0.30$ RU. Ranking by predicted risk, price, budget and menu order, we froze the first candidate with at most 11 strict exceedances in 512 filter draws. If no plan qualifies the test fails. On 2,048 independent validation draws, $q_{.9}\le0.30$ RU and at most 143 exceedances pass, at least 272 fail and other outcomes remain inconclusive. Deterministic prices use the exact inclusive cap. No substitution follows validation. Binomial references were .08 with tail $.01/(256\cdot2\cdot512)$ for filtering and .10 with $.005/3584$ per direction for validation (three stages seeded 310011--13). Both two-layer strata achieved full coverage on 128 circuits each. On double bridges at median overhead, U32 chose 8~s for 95 circuits and TWO for 40. The filter replaced the initial TWO choice in 12 cases and raised mean risk by 0.0000864 over all 128 circuits. Mean risk after filtering was 0.020113 for TWO, 0.020018 for H64 and 0.021743 for U32. THREE and CC coincided on every single bridge under both price scenarios.

\section{Paired transfer across graph and calibration}
We evaluated each of 128 vectors on both graphs under the Kingston (15 April 2026) and Marrakesh (26 February 2025) calibrations. Both graphs have bridge $(2,6)$. The second bridge is $(5,9)$ on A and $(3,11)$ on B.

\paragraph{Mask normalisation.}
The intersected masks in S2 retain codes $\{0,5,10,15\}$ on B and additionally $\{3,6,9\}$ on A. Each code represents $2^4$ histories. Diagonal alternatives have total absolute weight 1, cross alternatives $4|cs|=2|\sin\theta|$. Writing $u,v$ for the latter on the two bridges, the repeated bridge angles give weights $1,v^2,u^2,u^2v^2$ on the common codes and $uv$ on each extra code. Hence
\[
 \Gamma_B=(1+u^2)(1+v^2),\qquad \Gamma_A=\Gamma_B+3uv .
\]
All 512 compiled menus agreed within $3.6\times10^{-15}$. On B smaller $\Gamma$ coincided with heavier direct routing, precluding separate causal attribution.

\paragraph{Independent ideal check.}
Reversal replaces $0011$ by $1100$ on A without changing $\Gamma$ and preserves B's mask. For the ideal normalised internal $ZZ$ contribution without offset, let $f(s)$ reverse angles independently according to signs $s_k$. Diagonal terms are even and cross terms odd, giving each code's Walsh coefficient
\[
 W_b=2^{-4}\sum_{s\in\{-1,1\}^4}f(s)\prod_{k=1}^4s_k^{b_k}.
\]
Across 256 logical circuits the masked sum recovered $f(+,+,+,+)$ within $5.6\times10^{-17}$. Independently expanding each bridge as $cI-isZ\otimes Z$ on two six-qubit states and grouping ket and bra histories by bitwise exclusive OR reproduced all 4,096 coefficients within $1.4\times10^{-16}$. Reversing mask membership alone caused errors above $10^{-10}$ on all 128 A circuits and no B circuits. This checks K0 only.

\paragraph{One-second results.}
Cell means distinguish the implemented U32 policy from the retrospective minimum per circuit at frozen counts (Min.\ U32) and the relaxed lower bound $L_{32}$.
\tablein{{\footnotesize\setlength{\tabcolsep}{2.0pt}\begin{tabular}{lrrrrrrr}\toprule Cell & U32 & DG & CG & TWO & CC & Min. U32 & $L_{32}$\\ \midrule
KA & 0.02164 & 0.02194 & 0.02017 & 0.01970 & 0.02526 & 0.02159 & 0.02159\\
MA & 0.01945 & 0.01821 & 0.01787 & 0.01769 & 0.02232 & 0.01776 & 0.01776\\
KB & 0.02157 & 0.02644 & 0.02002 & 0.02002 & 0.02087 & 0.01979 & 0.01979\\
MB & 0.02504 & 0.03119 & 0.02041 & 0.02041 & 0.01722 & 0.01690 & 0.01689\\\bottomrule\end{tabular}}
}
\paragraph{Transfer tests.}
We specified one primary test, TWO versus U32 in MA. For each cell we used the gain rule $(0.0005,0.0002)$ over U32 (utility) and separately over the relaxed homogeneous bound. Only KA passed against the bound. Adaptation requires $(0.0002,0)$ against both fixed actions. The column \emph{Both} requires utility and adaptation jointly. THR requires $(0.0002,0)$ over the transferred $j=2$ rule plus noninferiority to TWO and the better K1 action. Cost requires both V2 price criteria under 3B validation. G, S and I denote pass, failure and inconclusive evidence.
\tablein{{\footnotesize\setlength{\tabcolsep}{3.1pt}\begin{tabular}{lccccc}\toprule Cell & Utility & Adaptation & Both & THR vs.\ $j{=}2$ & Cost\\ \midrule
KA & G & G & G & G & G\\
MA & G & I & I & S & G\\
KB & G & S & S & G & G\\
MB & G & S & S & G & G\\\bottomrule\end{tabular}}
}
\paragraph{Which component changed?}
In MA, 71 of 105 wins preserved direct $ZZ$ while changing $X$ and reallocating shots. Contributions divide the sum of paired gains by 128 and shares divide by the total mean gain.
\tablein{{\footnotesize\setlength{\tabcolsep}{4.2pt}\begin{tabular}{@{}llrrr@{}}\toprule U32 & TWO & $n$ & Contribution & Share (\%)\\\midrule DD & DG & 71 & 0.00102259 & 58.12 \\
DD & CG & 10 & 0.00038117 & 21.67 \\
DG & CG & 24 & 0.00035554 & 20.21 \\
DG & DG & 23 & 0.00000000 & 0.00 \\
\midrule Total &  & 128 & 0.00175930 & 100.00\\\bottomrule\end{tabular}}
}
In MA the correlation between predicted and K1 signed $ZZ$ bias gaps (DG minus CG) was $-0.880$, consistent with misranking of the actions. Against CG, TWO improved 35 cases, lost 59 and tied 34, with positive mean gain but negative lower bound. Across the entire budget grid THR matched TWO in all four cells. It nevertheless failed against $j=2$ and the K1 action in MA. Only eight of 103 single K1 transitions in MA were correctly bracketed. THR took the higher-risk K1 action at 759 of 1,536 grid points, compared with 50 in KA, six in KB and seven in MB.

\paragraph{Choice errors by device and graph.}
In the first four columns only, each letter denotes a complete plan, D for DG and C for CG. The first letter gives the prediction and the second the lower-risk K1 plan at one second. Zero and One count vectors by number of K1 switches over the twelve budgets. Located counts correctly bracketed switches. Wrong counts higher-risk choices across the grid.
\tablein{{\footnotesize\setlength{\tabcolsep}{2.2pt}\begin{tabular}{lrrrrrrrr}\toprule Cell & DD & DC & CD & CC & Zero & One & Located & Wrong\\ \midrule
KA & 20 & 7 & 1 & 100 & 46 & 82 & 46 & 50\\
MA & 35 & 59 & 0 & 34 & 25 & 103 & 8 & 759\\
KB & 0 & 0 & 0 & 128 & 114 & 14 & 9 & 6\\
MB & 0 & 0 & 0 & 128 & 122 & 6 & 4 & 7\\\bottomrule\end{tabular}}
}
Both B cells always chose CG at one second. Across the ten budgets THR gained 0.000045 in KB and 0.000013 in MB over CG, descriptively. In MB, CC beat TWO on 93 circuits and attained the U32 frozen-count minimum on 117.

\paragraph{Matched contrasts.}
For the one-second gain $S$ of TWO over U32, we computed differences within each vector before averaging. The interaction is $(S_{\rm MB}-S_{\rm MA})-(S_{\rm KB}-S_{\rm KA})$. The 2.5th and 97.5th percentiles use the same vector resamples and give descriptive pointwise intervals.
\tablein{{\footnotesize\setlength{\tabcolsep}{3.1pt}\begin{tabular}{lrrr}\toprule Difference & Mean & Lower & Upper\\ \midrule
KB-KA & -0.0003938 & -0.0008242 & 0.0000610\\
MA-KA & -0.0001848 & -0.0004428 & 0.0000799\\
MB-MA & 0.0028760 & 0.0021969 & 0.0034946\\
interaction & 0.0032698 & 0.0025451 & 0.0039594\\\bottomrule\end{tabular}}
}
The larger change across graphs under the Marrakesh snapshot concerns the contrast against the implemented selector. The constant CG choices on B preclude interpreting this interaction as a benefit from switching.

\paragraph{Cost transfer.}
Price validation covered all 64 vectors per cell (seeds 412211--13). Alternative packing groups equal remainders after packing full blocks. It minimises job count, then PUB count, retaining the original order on ties. Repricing the frozen plans preserved aggregate job and PUB counts and price quantiles across 3,584 rows. This checks repricing under shared overhead assumptions, leaving actual device charges uncertain.

For each overhead distribution, the table compares the original and alternative (primed) packaging. Backups count replacements before price validation. Each $q$ is the mean of within-vector 90th percentiles in model RU. Jobs are average counts. The common cap still permits different execution times.
\tablein{{\footnotesize\setlength{\tabcolsep}{3.1pt}\begin{tabular}{lllrrrrr}\toprule Cell & Scenario & Policy & Backups & $q$ & $q^{\prime}$ & Jobs & Jobs$^{\prime}$\\ \midrule
KA & median & U32 & 5 & 0.2560 & 0.2560 & 3.9720 & 3.9720\\
KA & median & TWO & 2 & 0.2455 & 0.2455 & 4.6806 & 4.6806\\
KA & p90 & U32 & 5 & 0.2648 & 0.2648 & 3.9720 & 3.9720\\
KA & p90 & TWO & 2 & 0.2548 & 0.2548 & 4.6806 & 4.6806\\
MA & median & U32 & 0 & 0.2676 & 0.2676 & 2.4531 & 2.4531\\
MA & median & TWO & 1 & 0.2492 & 0.2492 & 3.7803 & 3.7803\\
MA & p90 & U32 & 0 & 0.2741 & 0.2741 & 2.4531 & 2.4531\\
MA & p90 & TWO & 1 & 0.2578 & 0.2578 & 3.7803 & 3.7803\\
KB & median & U32 & 1 & 0.2701 & 0.2701 & 3.8613 & 3.8613\\
KB & median & TWO & 1 & 0.2583 & 0.2583 & 5.5427 & 5.5427\\
KB & p90 & U32 & 1 & 0.2350 & 0.2350 & 3.3770 & 3.3770\\
KB & p90 & TWO & 1 & 0.2682 & 0.2682 & 5.5427 & 5.5427\\
MB & median & U32 & 0 & 0.2618 & 0.2618 & 3.6170 & 3.6170\\
MB & median & TWO & 1 & 0.2585 & 0.2585 & 5.5246 & 5.5246\\
MB & p90 & U32 & 0 & 0.2517 & 0.2517 & 3.3670 & 3.3670\\
MB & p90 & TWO & 1 & 0.2685 & 0.2685 & 5.5246 & 5.5246\\\bottomrule\end{tabular}}
}

\twocolumn[{
\section{Paired measurements on IBM Kingston}
\label{sec:kingston-supp}
\par\begin{minipage}{\textwidth}\centering
\captionof{table}{Weighted contributions and normalised intrablock energy by width and parent. K0 is the ideal expectation of the finite circuit. Each signed component error subtracts its ideal contribution. The total error is $e=e_{ZZ}+e_X=\tfrac12+ZZ+X-\mathrm{K0}$. Both plans measure grouped $X$ directly. They use direct (DG) or cut (CG) execution for $ZZ$.}\label{tab:hwobserved}
{\small\setlength{\tabcolsep}{5pt}\begin{tabular}{@{}lcrrrrrr@{}}\toprule
Case & Plan & $ZZ$ & $X$ & $\Local$ & $e_{ZZ}$ & $e_X$ & $|e|$ \\ \midrule
12/039 & DG & $-0.034730$ & $-0.144491$ & $0.320778$ & $0.008519$ & $0.014395$ & $0.022914$ \\
12/039 & CG & $-0.039196$ & $-0.141587$ & $0.319217$ & $0.004053$ & $0.017300$ & $0.021353$ \\
\addlinespace[2pt]
12/079 & DG & $-0.098073$ & $-0.058539$ & $0.343389$ & $0.023303$ & $-0.004525$ & $0.018779$ \\
12/079 & CG & $-0.102533$ & $-0.048951$ & $0.348516$ & $0.018843$ & $0.005063$ & $0.023906$ \\
\addlinespace[2pt]
16/039 & DG & $-0.039544$ & $-0.134170$ & $0.326286$ & $0.004465$ & $0.025071$ & $0.029536$ \\
16/039 & CG & $-0.037264$ & $-0.137903$ & $0.324833$ & $0.006745$ & $0.021338$ & $0.028083$ \\
\addlinespace[2pt]
16/079 & DG & $-0.094510$ & $-0.052820$ & $0.352670$ & $0.030266$ & $-0.001020$ & $0.029246$ \\
16/079 & CG & $-0.094560$ & $-0.045623$ & $0.359817$ & $0.030216$ & $0.006177$ & $0.036393$ \\
\addlinespace[2pt]
20/039 & DG & $-0.038853$ & $-0.134937$ & $0.326210$ & $0.008386$ & $0.021611$ & $0.029997$ \\
20/039 & CG & $-0.034256$ & $-0.135295$ & $0.330449$ & $0.012982$ & $0.021254$ & $0.034236$ \\
\addlinespace[2pt]
20/079 & DG & $-0.091403$ & $-0.059621$ & $0.348976$ & $0.031586$ & $-0.002094$ & $0.029492$ \\
20/079 & CG & $-0.108611$ & $-0.058147$ & $0.333242$ & $0.014378$ & $-0.000620$ & $0.013758$ \\
\bottomrule\end{tabular}}
\end{minipage}\par\medskip
}]
\paragraph{Case selection.}
The two-pair selector (TWO) chose the smaller predicted root mean squared error $R$. Of 128 parents at 12 qubits, 100 favoured DG and eight favoured CG after requiring two feasible plans, positive summed sampling variance and a gap of at least 0.0005. For each direction we maximised $|R_{\rm DG}-R_{\rm CG}|/\sqrt{V_{\rm DG}+V_{\rm CG}}$, using forecast variances after allocation and breaking ties by ascending circuit signature.

The 16- and 20-qubit circuits extend the same two parents by adding columns to the ladders. We froze all six forecasts before computing ideal values or taking measurements, using the same 12-qubit model throughout. For 12/039, clipping the direct $ZZ$ bias raised DG risk from 0.011523 to 0.014880 at fixed counts, reversing its order with CG (0.013565). We kept the clipped forecast.

\paragraph{Pairing.}
Both plans were executed on a single IBM Kingston processor. The initial 12-qubit comparison was incomplete. Under an amendment we retained both plans for 039 and measured both anew for 079. We used separate shots and matched calibrations within pairs. The two 12-qubit pairs used different calibrations. Each cut attempt joined two fragments under a common branch (S2). Independent state-vector calculations verified all ideal terms within $10^{-10}$.

\paragraph{Direction.}
For selected plan $s$ and alternative $a$, a hit required $d=|e_a|-|e_s|>0.0002$ and a reversal $d<-0.0002$. Two hits on different choices allowed advancement. One hit or two on the same choice allowed descriptive continuation. Zero hits stopped testing. At 12 and 16 qubits TWO reduced mean absolute error relative to DG by 3.75\% and 2.47\%, respectively. Both gains came entirely from 039.

\par\smallskip\noindent\begin{minipage}{\linewidth}
\centering\captionof{table}{Choices, observed winners, $d$, $g=e_a^2-e_s^2$ and conditional 95\% percentile intervals for $d$. Positive $d$ favours TWO. The 20-qubit pairs are descriptive only.}\label{tab:hwoutcomes}
\fit{{\footnotesize\setlength{\tabcolsep}{3pt}\begin{tabular}{@{}lccrrrr@{}}\toprule
Case & TWO & Closer & $d$ & $10^4g$ & 2.5\% & 97.5\% \\ \midrule
12/039 & CG & CG & $0.001561$ & $0.6912$ & $-0.008956$ & $0.011980$ \\
12/079 & DG & DG & $0.005127$ & $2.1885$ & $-0.019206$ & $0.053847$ \\
\addlinespace[2pt]
16/039 & CG & CG & $0.001453$ & $0.8373$ & $-0.007700$ & $0.010549$ \\
16/079 & DG & DG & $0.007147$ & $4.6914$ & $-0.027453$ & $0.055457$ \\
\addlinespace[2pt]
20/039 & CG & DG & $-0.004239$ & $-2.7228$ & $-0.012363$ & $0.003774$ \\
20/079 & CG & CG & $0.015734$ & $6.8048$ & $-0.026991$ & $0.029835$ \\
\bottomrule\end{tabular}}
}\end{minipage}\par\smallskip

\paragraph{Uncertainty.}
We resampled complete attempts within streams 10,000 times, preserving branches, fragments and joint measurements. All intervals include zero. They assume exchangeable attempts, omit drift and variation across circuits, and did not determine advancement. At 16 qubits the signed $X$ difference overcame a larger $ZZ$ error in both selected plans. The four eligible comparisons share ancestry and cannot isolate a cutting effect.

\paragraph{Timing exclusion.}
At 20 qubits an extra 8~ns wait after a controlled-$Z$ gate in grouped $X$ affected both plans in both families (2,484 of 15,225 shots). We excluded this width for violating the schedule. The log places exclusion before estimation. Earlier access to some raw data cannot be ruled out.

\paragraph{Charges.}
At one nominal second per plan, the selected arms at 12 and 16 qubits cost 0.598720 resource units (RU) versus 0.366508 for DG, a 63.36\% increase. The comparison did not equalise charges. Including superseded jobs, the campaign incurred 2.286370 confirmed RU with 0.039930 pending at closure.

\section{Sensitivity to reconstruction and bias correction}
\label{sec:estimator}
We revisit V3 and V4 with the original counts for each pair. Only S9.3 also lets competitors reallocate time. These retrospective checks leave the decisions in S4--S7 unchanged.

\subsection{Resolving the two cross orientations}

The two local operations in a cross term have different adjoints. In the Pauli basis,
\[
\begin{array}{c|rrrr}
 Q&I&X&Y&Z\\ \hline
 F^\dagger(Q)&0&-Y&X&0\\
 M^\dagger(Q)&Z&0&0&I
\end{array}
\]
Indeed $F^\dagger(Q)=i[Z,Q]/2$ and $M^\dagger(Q)=\{Z,Q\}/2$. On a plus-state density operator, the forward images are $Y/2$ and $Z/2$, respectively. Each image equals the signed average of the corresponding two eigenstate preparations.

\paragraph{Order of the slots.}
The bridges repeat in both layers. Each history lists two preparation slots followed by two ordinary slots, both in bridge order. Entries give left and right operations. Here $\mathcal Z$ denotes conjugation by $Z$.
\begin{center}\small
\begin{tabular}{@{}cccr@{}}\toprule
Digit & Preparation & Ordinary & Weight\\\midrule
0 & $+X,+X$ & $I,I$ & $c^2$\\
1 & $-X,-X$ & $\mathcal Z,\mathcal Z$ & $s^2$\\
2 & $Z,Y$ & $F,M$ & $2cs$\\
3 & $Y,Z$ & $M,F$ & $2cs$\\\bottomrule
\end{tabular}\end{center}
The cross preparations use independent fair signs. Apply the coefficient sign once per history.

\paragraph{Term-level rule.}
Project the terminal term onto each block, including identity on an untouched block. Propagate backwards. A rotation about $P$ retains $Q$ and also permits $PQ$ up to phase if they anticommute. After the final $X$ rotations, remove paths killed by the indicated cross adjoint and toggle the local $Z$ factor on surviving cross paths. Diagonal options preserve support. Rewind second-layer internal $ZZ$, the preceding $X$ rotations and first-layer internal $ZZ$. Internal diagonal rotations commute with the bridge rotations in this ideal calculation.

At the input require $Y$ on an $F$ preparation, $Z$ on an $M$ preparation and $I$ or $X$ elsewhere. Set $m^*_{ah}=1$ if a path survives on each block for term $a$ and history $h$, and zero otherwise. This necessary test gives $m^*_{ah}\le m_{ah}$. Sample the union but score terms individually.

\paragraph{Counting and normalisation.}
Encode diagonal digits by 0 and cross digits by 1. Each word represents 16 histories. The table counts survivors in the union. The remaining words contribute zero. Both bases share each original column. Refined counts on B coincide across bases although the term masks differ.
\begin{center}\footnotesize
\setlength{\tabcolsep}{4pt}
\begin{tabular}{@{}lrrrrr@{}}\toprule
Word & A & A $ZZ^*$ & A $X^*$ & B & B refined\\\midrule
0000 &16&16&16&16&16\\
0011 &16&8&0&0&0\\
0101 &16&16&16&16&16\\
0110 &16&8&8&0&0\\
1001 &16&8&8&0&0\\
1010 &16&16&16&16&16\\
1111 &16&8&0&16&0\\\midrule
Total &112&80&64&64&48\\\bottomrule
\end{tabular}\end{center}

Each diagonal slot has mass one. The two orientations share the cross mass $u=2|\sin\theta_1|$ or $v=2|\sin\theta_2|$ equally. Both diagonal digits remain available together. Multiply each word mass by its retained fraction. With $D=1+u^2+v^2$,
\[
\begin{aligned}
 \Gamma_{A,ZZ}^*&=D+\tfrac32 uv+\tfrac12 u^2v^2,\\
 \Gamma_{B,ZZ}^*=\Gamma_{B,X}^*&=D,\quad
 \Gamma_{A,X}^*=D+uv .
\end{aligned}
\]
On B the refined $X$ union loses all of 1111. Eight terms retain 16 histories and four retain 24.

\subsection{What changes in the measured moments?}
Write $\alpha_h$ for the product of the four signed coefficients and $g$ for the sampling normaliser. Define $C_h=\sum_a w_a m'_{ah} y_a$, with terminal eigenvalue products $y_a$. The shared random sign $\sigma$ includes both coins and intermediate outcomes. For support $S$ and probabilities $|\alpha_h|/g$,
\begin{equation}
\begin{aligned}
 \mu &=\sum_{h\in S}\alpha_h\,E_h[\sigma C_h],\\
 E[Y^2]&=g\sum_{h\in S}|\alpha_h|\,E_h[C_h^2],\\
 E_h[C_h^2]&=\sum_{a,b} w_aw_b m'_{ah}m'_{bh}E_h[y_ay_b].
\end{aligned}
\end{equation}
Here $Y$ is one stream contribution. For $y_ay_b$ use the symmetric difference of the parity supports. The common history and cross terms preserve covariance.

Rescoring keeps $S,\Gamma$ and sets $m'=m^*$. Refined sampling uses $m^*$ with $S^*,\Gamma^*$. Removed histories score zero under rescoring, so for unchanged conditional channels the means coincide. The raw second moment scales by $\Gamma^*/\Gamma$ and both variances subtract the same $\mu^2$. Using $\Gamma^*$ on old draws would bias the mean.

\paragraph{Verification.}
For 1,536 streams across both bases and panels we contracted two compiled six-qubit fragments for every joint history. K0 means agreed with the uncut state vector within $4\times10^{-16}$. Original K1 means, second moments and variances agreed with the archive within $2\times10^{-15}$. Across estimator versions K1 means changed by less than $6\times10^{-17}$. We recomputed them because ideal zeros can acquire nonzero conditional means under noise.

For transfer $X$, explicit terminal probabilities provided a second check using the same Pauli propagator. Independent density matrices for vector 000 in all four cells gave discrepancies below $2.4\times10^{-14}$ over 256 histories and 64 strings per fragment. An asymmetric four-qubit enumeration detected deliberate errors in orientation, ordering, signs, normalisation, zero handling and covariance.

\paragraph{Variance and resources.}
For $ZZ$ on V3, the original, rescored and refined mean variances per attempt were 0.247018, 0.060428 and 0.043556. The corresponding $X$ means were 0.196952, 0.053074 and 0.031566 on V3 and 0.114205, 0.037977 and 0.026039 on transfer. Both steps reduced variance in every stream. Executions per attempt and reserved durations stay fixed. Packaging and charges can change.

\subsection{Comparing fixed and adaptive plans}
At one second on V3 without subtraction, rescored CG minimised risk at assigned counts on 254 circuits. Refined sampling raised this to 256 (Table~\ref{tab:timegrid}). We compare the best fixed mean $F_{64}$ with the average of circuit-wise minima $O_m$ over $m$ pairs. The menus allow 16 direct, 32 homogeneous or all 64 pairs. $O_2$ uses only DG and the indicated CG.

\begin{table*}[t]\centering
\caption{V3 mean RMSE on the normalised scale, 256 circuits per budget, $\lambda=0$. Score only refers to CG. Stars denote refined sampling. TWO retains its actions. DG wins count strict improvements over CG$^*$. Min gap gives the smallest continuous lower endpoint for DG minus central CG$^*$ risk across circuits.}\label{tab:timegrid}
{\footnotesize\setlength{\tabcolsep}{4pt}\fit{\begin{tabular}{@{}rrrrrrrrrr@{}}\toprule
$T$ (s) & DG & CG & TWO & Score only & CG$^*$ & TWO$^*$ & $O_2^*$ & DG wins & Min gap\\\midrule
0.25 & 0.022721 & 0.029166 & 0.022349 & 0.022387 & 0.021550 & 0.021942 & 0.021041 & 56 & -0.0082292\\
0.5 & 0.022308 & 0.023985 & 0.021224 & 0.019773 & 0.019285 & 0.020469 & 0.019256 & 8 & -0.0025921\\
0.75 & 0.022169 & 0.021920 & 0.020468 & 0.018798 & 0.018450 & 0.019494 & 0.018448 & 2 & -0.0003310\\
1 & 0.022099 & 0.020785 & 0.019943 & 0.018284 & 0.018013 & 0.018868 & 0.018013 & 0 & 0.0010222\\
1.25 & 0.022056 & 0.020059 & 0.019533 & 0.017966 & 0.017743 & 0.018447 & 0.017743 & 0 & 0.0016740\\
1.5 & 0.022028 & 0.019553 & 0.019221 & 0.017749 & 0.017560 & 0.018123 & 0.017560 & 0 & 0.0017180\\
2 & 0.021993 & 0.018891 & 0.018744 & 0.017473 & 0.017328 & 0.017584 & 0.017328 & 0 & 0.0017735\\
3 & 0.021958 & 0.018188 & 0.018150 & 0.017190 & 0.017091 & 0.017162 & 0.017091 & 0 & 0.0018294\\
4 & 0.021940 & 0.017817 & 0.017817 & 0.017046 & 0.016970 & 0.016970 & 0.016970 & 0 & 0.0018575\\
6 & 0.021923 & 0.017432 & 0.017432 & 0.016900 & 0.016849 & 0.016849 & 0.016849 & 0 & 0.0018856\\
8 & 0.021914 & 0.017232 & 0.017232 & 0.016826 & 0.016787 & 0.016787 & 0.016787 & 0 & 0.0018998\\
10 & 0.021908 & 0.017110 & 0.017110 & 0.016781 & 0.016750 & 0.016750 & 0.016750 & 0 & 0.0019083\\
\bottomrule\end{tabular}
}}
\end{table*}

\begin{table*}[t]\centering
\caption{One-second V3 contrasts. Absolute differences, descriptive intervals and extrema use thousandths of the normalised energy. Percentages use the unrounded mean of $A$. Signs count positive, zero and negative circuit differences.}\label{tab:factorcontrasts}
{\footnotesize\setlength{\tabcolsep}{3pt}\fit{\begin{tabular}{@{}lclrrrrrrrrr@{}}\toprule
Mask & $\lambda$ & $A-B$ & Mean & 2.5\% & 97.5\% & \% of $A$ & $+$ & $0$ & $-$ & Min & Max\\\midrule
Original & 0 & O32$-$O64 & 1.836189 & 1.681774 & 1.991108 & 8.4453 & 201 & 55 & 0 & 0.00000 & 4.74965\\
 &  & F64$-$O64 & 0.878584 & 0.599329 & 1.187051 & 4.2271 & 55 & 201 & 0 & 0.00000 & 16.17753\\
 &  & F64$-$TWO & 0.841138 & 0.559589 & 1.150095 & 4.0469 & 51 & 197 & 8 & -1.98589 & 16.17753\\
 &  & O16$-$O32 & 0.350416 & 0.265074 & 0.443072 & 1.5861 & 73 & 183 & 0 & 0.00000 & 4.23177\\
Refined & 0 & O32$-$O64 & 1.484013 & 1.418608 & 1.549177 & 7.6117 & 256 & 0 & 0 & 0.01808 & 2.94236\\
 &  & F64$-$O64 & 0.000000 & 0.000000 & 0.000000 & 0.0000 & 0 & 256 & 0 & 0.00000 & 0.00000\\
 &  & F64$-$TWO & -0.855426 & -1.056613 & -0.659873 & -4.7491 & 0 & 197 & 59 & -5.31008 & 0.00000\\
 &  & O16$-$O32 & 2.596099 & 2.452443 & 2.740952 & 11.7510 & 253 & 3 & 0 & 0.00000 & 5.44107\\
Original & 1 & O32$-$O64 & 0.000969 & 0.000000 & 0.002908 & 0.0387 & 1 & 255 & 0 & 0.00000 & 0.24813\\
 &  & F64$-$O64 & 0.236055 & 0.198244 & 0.276767 & 8.6159 & 234 & 22 & 0 & 0.00000 & 2.03636\\
 &  & F64$-$TWO & -4.892274 & -5.359637 & -4.436219 & -178.5661 & 2 & 0 & 254 & -14.46315 & 1.06207\\
 &  & O16$-$O32 & 0.000000 & 0.000000 & 0.000000 & 0.0000 & 0 & 256 & 0 & 0.00000 & 0.00000\\
Refined & 1 & O32$-$O64 & 0.002170 & 0.000000 & 0.006510 & 0.0866 & 1 & 255 & 0 & 0.00000 & 0.55548\\
 &  & F64$-$O64 & 0.237256 & 0.198925 & 0.278355 & 8.6598 & 234 & 22 & 0 & 0.00000 & 2.03636\\
 &  & F64$-$TWO & -2.528379 & -2.731075 & -2.329435 & -92.2849 & 2 & 0 & 254 & -6.20322 & 1.38649\\
 &  & O16$-$O32 & 0.000000 & 0.000000 & 0.000000 & 0.0000 & 0 & 256 & 0 & 0.00000 & 0.00000\\
\bottomrule\end{tabular}
}}
\end{table*}

\paragraph{Can reallocation displace the fixed identity?}
For independent streams with bias $b_j$, variance $v_j$ and time $t_j$, Cauchy--Schwarz gives
\[
 R_p^2\ge B_p+A_p/T,\quad B_p=(\sum_j b_j)^2,\quad
 A_p=(\sum_j\sqrt{v_jt_j})^2 .
\]
Dropping caps and integrality for the competitors gives a lower bound attained for positive variances at fractional counts proportional to $\sqrt{v_j/t_j}$. We checked the bound on all 196,608 V3 allocations.

At one second the archived CG$^*$ counts give mean \val{NewMeanCG}. The circuit-wise homogeneous minimum averages \val{NewArchiveHom} with archived counts and \val{NewEllHom} under the relaxation. These give reductions of \val{NewArchive}\% and \val{NewRelax}\%, respectively. All \val{NewWin} margins against the nearest of the other 63 relaxed pairs were positive. On circuit \val{NewClosest}, CG$^*$ gave \val{NewMinCG} against \val{NewMinOther} for CC$^*$, the smallest difference (\val{NewMargin}). The nearest alternatives tied on \val{NewMany} circuits. No tie involved CG$^*$. Relaxing CG$^*$ itself gives mean \val{NewFreeCG}. The strict comparison at archived CG$^*$ counts failed on at least one circuit at each other tabulated time. Failure alone does not identify a better integer plan. A direct check does on circuit \val{NewClosest} at 1.25~s, where CC$^*$ beats CG$^*$ at their archived counts.

\paragraph{Perturbation check.}
For unchanged streams we used the archived intervals for K1 and K0, subtracting opposite endpoints for $b$, and the archived variance intervals. For each changed stream we separately allowed absolute perturbations of $10^{-7}$ in $b$ and $v$, truncating $v$ below at zero. This is a prescribed sensitivity scenario. It provides no error bound for the new physical moments or the device.

Sum the bias intervals first. The lower square $B_p^-$ is zero when the sum contains zero and otherwise the square of its nearest endpoint. Use the farthest endpoint for $B_*^+$ of CG$^*$ and lower variances in $A_p^-$. At the archived one-second counts $c_j$ of CG$^*$, put $V^+=\sum_jv_j^+/c_j$. Comparing $\sqrt{B_*^++V^+}$ with each $\sqrt{B_p^-+A_p^-/T}$ still leaves at least \val{NewGapSafe} RMSE on every circuit. The closest case remains \val{NewClosest} against CC$^*$. The reduction relative to the mean homogeneous lower bound is at least \val{NewSafePct}\%.

\paragraph{Sufficiency over a time interval.}
Choose counts separately for each circuit and let
\[
 s=\sum_j c_jt_j,\quad \tau=\sum_j t_j,\quad
 n_j(T)=\left\lceil (T-\tau)c_j/s\right\rceil .
\]
Here $t_j>0$, $c_j\ge1$, $s>0$ and $T>\tau$. Each count is positive. Each ceiling adds less than one attempt, so total duration is strictly below $(T-\tau)+\tau=T$. Monotonicity makes a cap check at the right endpoint sufficient. Since $n_j(T)\ge (T-\tau)c_j/s$, the squared risk is at most $B_*^++sV^+/(T-\tau)$. Multiplication of the competing lower bound minus this upper bound by $T(T-\tau)>0$ yields
\[
\begin{aligned}
 Q_p(T)={}&(B_p^--B_*^+)T(T-\tau)\\
          &+A_p^-(T-\tau)-sV^+T .
\end{aligned}
\]
Strict positivity for every other pair suffices. We tested both endpoints and any interior vertex of a convex quadratic. Endpoints suffice for concave, linear and constant cases. Contact with zero fails. We used outward integer bounds for radicals and exact rational extrema, cross-checked by a separate rational implementation on the same binary64 inputs.

On $[0.80,1.05]$~s, $\tau$ was at most \val{NewTau}~ms and the largest count was \val{NewNmax} against a cap of 100,000. The scaled vectors at one second differed from the archived vectors on all 256 circuits. Across 16,128 comparisons per scenario the minima of $Q$ exceeded $\val{NewQmid}\times10^{-7}$ centrally and $\val{NewQsafe}\times10^{-7}$ under perturbation, in $\mathrm{s}^2$ for dimensionless energy. Both occurred at 1.05~s on circuit \val{NewClosest} against CC$^*$. The interval was chosen after inspection in an earlier audit. Its endpoints do not estimate switching thresholds. The test establishes sufficiency of the recipe identities within this model and menu, leaving their counts open to improvement.

\paragraph{A quarter second.}
With just DG and CG$^*$, the oracle $O_2$ lowers mean risk from CG$^*$ by \val{NewGarc}\% at archived counts and by \val{NewGfree}\% when each uses its own continuous optimum. DG wins on \val{NewDGarc} and \val{NewDGfree} circuits, respectively, at central moments. For the separate integer question let $F$ and $O$ be the best fixed and circuit-wise mean risks over all 64 identities, each with optimised integer counts per circuit. Let $L$ average the circuit-wise minimum of the 64 relaxed lower bounds. For $U$ use the upper risk of CG$^*$ at
\[
 n_j=\left\lfloor
 \frac{T\sqrt{v_j/t_j}}{\sum_k\sqrt{v_kt_k}}
 \right\rfloor
\]
from central moments. All counts, caps and costs were feasible. Relaxation gives $L\le O$, and an adaptive oracle can use the fixed winner, which in turn can do at least as well as this construction. Hence $0\le L\le O\le F\le U$. Under perturbation, $L\ge\val{NewLbound}$ and $U\le\val{NewUbound}$. Thus $F-O\le U-L\le\val{NewUpper}$ and $1-O/F\le1-L/U\le\val{NewUpperPct}\%$, using unrounded bounds and rounding each result outwards. These bounds neither solve the integer problem exactly nor measure the performance of TWO.

\begin{table*}[t]\centering
\caption{One second on 128 matched vectors per cell at archived counts. Fixed minimises mean K1 risk in each cell. Let $C$ be CG or CG$^*$ according to the sampling law. Oracle risks, $\Delta_C=R_C-O_{64}$ and $\Delta_F=F_{64}-O_{64}$ use thousandths of the normalised energy. Percentages divide by the respective reference means. Counts $n_C,n_F$ give exact matches to the circuit minimum. Mix is $100(1-O_{64}/O_{32})$. UG denotes direct union and grouped cones for $ZZ$ and $X$, respectively.}\label{tab:symmetric}
{\footnotesize\setlength{\tabcolsep}{3pt}\fit{\begin{tabular}{@{}llrlrrrrrrrrrr@{}}\toprule
Cell & Law & $\lambda$ & Fixed & $O_{16}$ & $O_{32}$ & $O_{64}$ & $\Delta_C$ & \% & $n_C$ & $\Delta_F$ & \% & $n_F$ & Mix (\%)\\\midrule
KA & Original & 0 & CG & 21.9356 & 21.5912 & 19.6461 & 0.5205 & 2.581 & 107 & 0.5205 & 2.581 & 107 & 9.009\\
 & Original & 1 & UU & 2.4749 & 2.4749 & 2.4749 & 7.9849 & 76.339 & 0 & 0.3124 & 11.207 & 10 & 0.000\\
 & Refined & 0 & CG$^*$ & 21.9356 & 19.3343 & 17.8995 & 0.0000 & 0.000 & 128 & 0.0000 & 0.000 & 128 & 7.421\\
 & Refined & 1 & UU & 2.4749 & 2.4749 & 2.4749 & 3.8235 & 60.706 & 0 & 0.3124 & 11.207 & 10 & 0.000\\
\midrule
MA & Original & 0 & CG & 18.2065 & 17.7608 & 16.8179 & 1.0481 & 5.866 & 91 & 1.0481 & 5.866 & 91 & 5.309\\
 & Original & 1 & UU & 2.5284 & 2.5284 & 2.5284 & 8.1132 & 76.240 & 0 & 0.5132 & 16.873 & 30 & 0.000\\
 & Refined & 0 & CG$^*$ & 18.2065 & 15.3487 & 15.0057 & 0.1869 & 1.230 & 71 & 0.1869 & 1.230 & 71 & 2.235\\
 & Refined & 1 & UU & 2.5284 & 2.5284 & 2.5284 & 3.7879 & 59.970 & 0 & 0.5132 & 16.873 & 30 & 0.000\\
\midrule
KB & Original & 0 & CG & 20.4823 & 19.7933 & 19.6311 & 0.3881 & 1.939 & 58 & 0.3881 & 1.939 & 58 & 0.819\\
 & Original & 1 & UU & 2.4164 & 2.4164 & 2.4164 & 5.0672 & 67.710 & 0 & 0.2923 & 10.790 & 34 & 0.000\\
 & Refined & 0 & CC$^*$ & 20.4823 & 18.7222 & 18.7214 & 0.5433 & 2.820 & 3 & 0.0037 & 0.020 & 124 & 0.004\\
 & Refined & 1 & UU & 2.4164 & 2.4164 & 2.4164 & 3.2871 & 57.633 & 0 & 0.2923 & 10.790 & 34 & 0.000\\
\midrule
MB & Original & 0 & CC & 24.2451 & 16.8996 & 16.5209 & 3.8866 & 19.045 & 31 & 0.6977 & 4.052 & 93 & 2.241\\
 & Original & 1 & UG & 3.3854 & 3.3854 & 3.3674 & 6.1769 & 64.718 & 0 & 1.0475 & 23.726 & 28 & 0.530\\
 & Refined & 0 & CC$^*$ & 24.2451 & 14.5676 & 14.5494 & 4.9746 & 25.479 & 4 & 0.0183 & 0.125 & 124 & 0.125\\
 & Refined & 1 & UG & 3.3854 & 3.3846 & 3.2727 & 4.5506 & 58.168 & 0 & 1.1422 & 25.872 & 23 & 3.308\\
\bottomrule\end{tabular}
}}
\end{table*}

\paragraph{Five fixed correction fractions.}
With original signed forecast $f=f_{ZZ}+f_X$, the corrected estimate $Y-\lambda f$ has bias $b-\lambda f$ and unchanged variance. Reselection minimises $(1-\lambda)^2 f^2+\widehat V$ at archived counts. At $\lambda=1$ this ignores forecast error. Signed errors add before squaring. Each affected stream receives its recomputed moments in every candidate. The old forecasts remain fixed.

The table gives one-second V3 means for original masks and DG counts after reselection out of 256.
\begin{center}\footnotesize\setlength{\tabcolsep}{2.8pt}
\fit{\begin{tabular}{@{}lrrrrr@{}}\toprule
$\lambda$ & DG & CG & TWO & Reselect & DG uses\\\midrule
0 & 0.022099 & 0.020785 & 0.019943 & 0.019943 & 59\\
0.25 & 0.016730 & 0.017491 & 0.015922 & 0.015798 & 113\\
0.5 & 0.011427 & 0.014582 & 0.012196 & 0.011312 & 182\\
0.75 & 0.006375 & 0.012364 & 0.009089 & 0.006413 & 248\\
1 & 0.003373 & 0.011474 & 0.007632 & 0.003373 & 256\\
\bottomrule\end{tabular}
}\end{center}
With full subtraction DG beats CG in all 256 cases on the original support. After refinement \emph{and} full subtraction, DG beats CG$^*$ in 250, and CG$^*$ wins six. An estimator chosen from this grid needs independent evaluation.

\subsection{Paired uncertainty and transfer}
For Table~\ref{tab:factorcontrasts} we drew 50,000 paired samples of whole circuits with replacement in canonical order (PCG64 seed 310001), reselecting the fixed winner each time. Intervals use linear 2.5th and 97.5th percentiles without multiplicity correction. Signs use the panel winner. Positive $A-B$ favours $B$.

In all 50,000 V3 bootstrap resamples at one second with the original estimator and $\lambda=0$, CG was the best fixed pair. The relaxed fixed bound minus the upper endpoint of TWO had 51 positive and 205 negative differences. Its mean interval was $[0.000555,0.001145]$. The homogeneous bound gave 193 positive and 63 negative differences and an interval of $[0.001638,0.001957]$.

With refinement alone, the fixed CG$^*$ attained the minimum on each source circuit, so $F_{64}=O_{64}$. Every resample can therefore use the same minimiser. Such degeneracy gives no population guarantee. With full forecast subtraction, UU (union in both bases) minimised mean risk in 49,753 resamples under either mask. The alternatives were L-union with D1 (242) and D1 with L-union (five), in $ZZ,X$ order.

For each resample with multiplicities $m_i$ and reference risks $y_i$, we evaluate $\min_p\sum_i m_i(R_{ip}-y_i)/N$. This avoids subtracting two rounded means. A zero gap against $O_{64}$ requires a common minimiser on all sampled circuits. The logical and numerical tests agreed on 700,000 draws across 14 settings. For score-only V3 without subtraction, \val{NewZeroV} draws gave exactly zero. For original KB without subtraction, $F_{64}-\mathrm{TWO}$ was exactly zero \val{NewZeroK} times and negative \val{NewRareK} times when grouped direct measurement of both bases won. All three reported percentiles in that contrast were zero despite those exceptions.

\paragraph{Transfer.}
We keep vectors paired across cells. For DG the root mean square residual bias was 0.001336 on 207 V3 circuits with both groups in range and 0.002052 on 49 outside. In MA every DG circuit had a flag and the residual reached 0.004882. These comparisons cannot isolate extrapolation.

\paragraph{Refining both groups on V4.}
Table~\ref{tab:symmetric} refines both bases at fixed forecasts and counts. No nonzero separation from a minimum was within $10^{-12}$. The only ties were five on original KA at $\lambda=0$, all excluding CG. Only refined KA at zero subtraction admits a common minimiser. Although CC$^*$ on KB and MB leaves just \val{NewextraKB}\% and \val{NewextraMB}\% to the oracle in that comparison, it misses four vectors in each. The transported CG$^*$ has much larger gaps. 

With $\lambda=1$, the mixed menu improved the homogeneous minimum only in MB among the transfer cells. It helped on \val{NewMBold} vectors under the original law and \val{NewMBmix} after refinement, with a \val{NewMBpct}\% reduction in the latter mean. The one-circuit finding therefore belongs to V3. Both oracle gaps require K1 and overlap. Our V4 analysis fixes counts. The interval result applies only to V3.

\subsection{Rescoring Kingston measurements}
For the four eligible comparisons in S8 we rebuilt the masks by width. The ideal weighted $ZZ$ terms matched the state vector within $10^{-10}$. The refined union contained 80 of 112 histories. We kept the original $\Gamma$, signs, zero scores, $X$ estimates and charges. We reused the same 10,000 within-stream draws across methods and weighted all pairs equally.

Rescoring improved CG in three cases. In 12/079 its absolute error rose from 0.023906 to 0.035285, outweighing those gains. The mean reduction was $-0.001685$ with conditional 95\% interval $[-0.012618,0.013664]$. TWO used CG only for 039 and gave a rescored mean error of 0.023663. The device sampled only the original law.

\end{document}